\documentclass[submission, Phys]{SciPost}

\usepackage{amsmath,amssymb,amsthm,mathtools}
\usepackage{xcolor}
\usepackage{framed}
\usepackage{enumitem}
\usepackage{hyperref}
\usepackage{physics}
\usepackage{bm}
\usepackage{comment}
\usepackage{bbm}

\newcommand{\Order}[1]{\Theta\!\left(#1\right)}
\newcommand{\squarelattice}{\mathcal{L}}

\newenvironment{boxedthm}
  {\begin{shaded}\begin{theorem}}
  {\end{theorem}\end{shaded}}

\newenvironment{boxedlem}
  {\begin{shaded}\begin{lemma}}
  {\end{lemma}\end{shaded}}

\newenvironment{boxedprop}
  {\begin{shaded}\begin{proposition}}
  {\end{proposition}\end{shaded}}

\newenvironment{boxeddef}
  {\begin{shaded}\begin{definition}}
  {\end{definition}\end{shaded}}

\newenvironment{restated}[3][]{%
  \begin{shaded}\noindent\textbf{#2~\ref{#3}}%
  \if\relax\detokenize{#1}\relax\else\ (#1)\fi\textbf{.}\itshape\ }
  {\end{shaded}}
  
\theoremstyle{plain}
\newtheorem{theorem}{Theorem}[section]
\newtheorem{lemma}[theorem]{Lemma}
\newtheorem{proposition}[theorem]{Proposition}

\newtheorem{fact}[theorem]{Fact}

\theoremstyle{definition}
\newtheorem{definition}[theorem]{Definition}
\newtheorem{example}[theorem]{Example}
\newtheorem{remark}[theorem]{Remark}

\newcommand{\mcell}{m}
\newcommand{\ncell}{q}
\newcommand{\F}{\mathbb F_2}
\newcommand{\R}{R}
\newcommand{\Hf}{\mathbb H}

\newcommand{\Laurent}{\mathbb F_2[x^{\pm 1},y^{\pm 1}]}
\newcommand{\coker}{\operatorname{coker}}
\newcommand{\im}{\operatorname{im}}

\newcommand{\ham}{\mathcal H}
\newcommand{\antipode}[1]{\overline{#1}}
\newcommand{\transpose}{\mathsf T}

\newcommand{\CH}{\mathcal C_H}
\newcommand{\RH}{\mathcal R_H}

\newcommand{\Tor}{\operatorname{Tor}}

\renewcommand\vec{\bm}

\definecolor{shadecolor}{RGB}{245,245,245}
\DeclareMathOperator{\ann}{ann}

\begin{document}

\begin{center}{\Large \textbf{
On the Structure of Translation-Invariant, Linear Constraint Models in Two Dimensions}}\end{center}

\begin{center}
Domagoj Perkovi\'{c}\textsuperscript{1*}
and
Benedikt Placke\textsuperscript{1$\dagger$}
\end{center}

\begin{center}
{\bf 1} Rudolf Peierls Centre for Theoretical Physics, Clarendon Laboratory, Parks Road, Oxford OX1 3PU, United Kingdom
\\
\vspace{1em}

*\,{\color{blue}\href{mailto:domagoj.perkovic@physics.ox.ac.uk}{domagoj.perkovic@physics.ox.ac.uk}}
\quad\quad
$\dagger$\,{\color{blue}\href{mailto:benedikt.placke@physics.ox.ac.uk}{benedikt.placke@physics.ox.ac.uk}}

\end{center}

\begin{center}
\today
\end{center}

\section*{Abstract}
{\bf
We present a classification of translation-invariant (TI) linear constraint models (LCM) in two dimensions. LCMs here are models such that all interactions are finite products of Ising variables with a negative prefactor. 
We show that all TI-LCMs either (i) have local symmetries, (ii) are equivalent to a trivial paramagnet, (iii) admit self-similar excitations, or (iv) are equivalent to copies of non-interacting, two-dimensional Ising models. Importantly, the notion of `equivalence' used here preserves several essential properties like the number of ground states and validity of Peierls' argument. 

}

\vspace{10pt}
\noindent\rule{\textwidth}{1pt}
\tableofcontents\thispagestyle{fancy}
\noindent\rule{\textwidth}{1pt}
\vspace{10pt}

\section{Introduction and summary of results}
\label{sec:intro}

A fundamental question in statistical mechanics is what structural constraints are imposed on models by the presence of symmetries and a given spatial dimensionality. A particularly interesting symmetry to study is translation symmetry, given its prevalence in practice, as well as the compact representation it enables for infinite systems. One of the strongest possible results one could hope for in this context is a ``classification'' of all models with a certain symmetry and/or restricted dimensionality.

There are few examples of such results, one of the most notable perhaps being the classification of translation-invariant topological quantum stabilizer Hamiltonians in two dimensions \cite{Yoshida_2011,Bombin_2012,Haah_2021}.

Bombin et al. \cite{Bombin_2012,Bombin_2014} first showed that in translation-invariant topological stabilizer codes (TSCs), all operators can be built from string-like operators, and that different classes of string-like operators create different anyonic excitations, i.e. they carry different topological charges. From there, under certain assumptions, they showed that the anyonic content is equivalent to that of copies of the toric code.
Finally, under the same assumptions, they proved that the local commuting-projector Hamiltonians realizing TSCs are equivalent to copies of the toric code Hamiltonian up to conjugation by a finite-depth unitary circuit, the addition of ancillas, and a redefinition of stabilizers.

Haah then introduced the polynomial formalism \cite{Haah_2013}, an algebraic description of translation-invariant infinite-system Pauli stabilizer Hamiltonians, and using this framework he recovered Bombin’s result on string-like operators. 
 He then relaxed Bombin’s assumptions and proved the corresponding equivalence for translation-invariant CSS codes over prime-dimensional qudits \cite{Haah_2017}.
 Finally, he extended this result to all translation-invariant topological Pauli stabilizer codes over prime-dimensional qudits \cite{Haah_2021}. Interestingly, in Haah’s formalism it is sufficient to use finite-depth Clifford unitary circuits, rather than arbitrary finite-depth unitaries.
 Subsequent work extended these structural results to generalized Pauli stabilizer codes in two dimensions, including nonprime qudits, and developed algorithmic methods for extracting topological data such as anyons, string operators, boundaries, and defects \cite{Liang_2024,liang2026operatoralgebraalgorithmicconstruction,Ellison_2023}.
Very recently, Li and Williamson \cite{li2026classification_any_d} partially extended the full classification of two-dimensional stabilizer codes to any finite dimension, by showing that a large class of translation-invariant topological stabilizer codes are equivalent to copies of toric codes in the same ambient dimension.

Remarkably, no comparably strong result exists for the corresponding class of classical statistical-mechanics models: translation-invariant, linear constraint models (TI-LCMs) in two dimensions. Although there have been several studies, these typically focus on specific properties of particular subclasses of models \cite{Yoshida_self_correction,day2012isingferromagnetselfcorrectingphysical,Poulin_2019,Zhang_2026,Li_2025,garrahan_CA,Carmona_P_rez_2025,Mathur_2016}.

Consider a square lattice $\squarelattice = \mathbb Z^2$, where each unit cell $r \in \squarelattice$ hosts a finite set of Ising variables labelled by $a \in \{1,\dots,q\}$, so that a single site is denoted $\ell = (r,a)$ and carries an Ising variable $\sigma_\ell = \sigma_{r,a} \in \{\pm 1\}$. The Hamiltonian of translation-invariant LCMs then takes the form\footnote{Note that for our formal results, we will work on the infinite lattice, where the notion of defining a model Hamiltonian becomes subtle. However, we defer the formal definitions to later parts of the paper.}
\begin{equation}
\label{eq:hamiltonian_intro1}
\mathcal H_{\mathrm{phys}}
= -\frac{1}{2}\sum_{i=1}^{m}J_i
\sum_{r\in\squarelattice}
\prod_{\ell \in B^{(i)}_{r}} \sigma_\ell.
\end{equation}
Here each $B^{(i)}_{r}$ is a finite set of sites $\ell = (r', a)$---a ``local constraint''---and the corresponding term in the Hamiltonian is simply the product of the Ising variables on those sites. There are $m$ different types of local constraint, labelled by $i = 1,\dots,m$, and each type is repeated at every unit cell $r \in \squarelattice$ by translation: $B^{(i)}_{r}$ is just $B^{(i)}_{0}$ shifted by $r$. WLOG, we enforce that the origin $r=0$ itself lies in $B_{0}^{(i)}$, by choosing the representative accordingly.
Here, \(J_i>0\) are the coupling strengths. Since their magnitudes are not essential for our formalism, we set \(J_i=1\) from here on, although our results readily generalize to arbitrary values of \(J_i\), as explained in Appendix~\ref{app:finite-couplings}. 

We note that models of the form of \autoref{eq:hamiltonian_intro1} are also referred to as ``linear constraint satisfaction problems'' (linear CSP) or ``XORSAT Hamiltonians'' \cite{MezardRicciTersenghiZecchina2003,XORSAT,XORSAT2,XORSAT3}. This is because the Hamiltonian can also be viewed as acting on bits $b_{\ell} \in \{0, 1\}$, in which case the product of variables maps to XORSAT clauses between the corresponding bits. We will use the fact that models are ``linear'' in an algebraic sense, that is the unfrustrated ground states of $\mathcal H$ form a vector space (over the finite field $\mathbb F_2$), as explained in detail later.

The difficulty in obtaining a classification similar to that of topological quantum stabilizer Hamiltonians is two-fold. First, one needs a suitable definition of ``equivalence'' on the set of Hamiltonians considered, which preserves desirable properties. In the case of quantum stabilizer Hamiltonians, finite-depth unitary circuits preserve, for example, qualitative behaviour of correlation functions between local observables \cite{Bravyi_2006,Chen_2010,HastingsWen2005}. This makes them natural for classification of these models, but they have no obvious direct classical counterpart.  
Second, on a more technical level the restriction to topologically non-trivial phases in the quantum case imposes algebraic structure in addition to linearity and translation invariance, and this structure is used when deriving the classification results.
In this paper, we overcome both of these obstacles and provide a structure theorem for classical translation-invariant linear constraint models in two dimensions:

\begin{boxedthm}[Structure theorem (informal)]\label{thm:informal}

    For every two-dimensional translation-invariant finite-range linear constraint model at least one of the following is true:
    \begin{enumerate}
        \item the model has a local spin-flip symmetry
        \item the model is equivalent to a paramagnet
        \item the model has self-similar excitations
        \item the model is equivalent to finitely many independent copies of the standard two-dimensional Ising model and paramagnets. The model then satisfies Peierls' condition in the sense of Pirogov--Sinai theory.
    \end{enumerate}
    
\end{boxedthm}

The first challenge is to define the right notion of equivalence, one that preserves the key physical properties of the model. In this paper, we say that two models are equivalent if their local constraints can be transformed into one another using the following operations.
First, we allow a local, translation-invariant relabelling of the bit variables. This does not change the free-energy density and preserves the correlation functions up to a local transformation.
Second, we allow replacement of the local constraints by their product with another check. This preserves the ground-state structure and Peierls' condition. 

Then the model falls into one of the four classes described in Theorem~\ref{thm:informal}.
We now explain what we mean by these classes.

First, a model has local spin-flip symmetry if there exists a non-trivial finite local spin flip, supported on a bounded region, that leaves all local constraints invariant. Equivalently, the model admits a non-trivial local symmetry generated by a finite product of spin flips. For example, the $\mathbb{Z}_2$ lattice gauge theory falls into this category \cite{Wegner1971_gauge,Kogut1979_gauge}.
Second, a paramagnet is a model with no interaction terms between spins, so its local constraints are just single-variable terms and its Hamiltonian is of the form
$\mathcal H_{\rm phys} = -\sum_\ell \sigma_\ell $.
The third category are models which admit a family of self-similar excitations with constant energy but growing size. Such models are associated with slow, glassy dynamics and include the Newman--Moore model \cite{Newman_Moore,glassy_prem}.
Finally, the last category are models equivalent to $k$ copies of the two-dimensional Ising model, $\mathcal{H}_{\rm Ising}=-\sum_{x,y}\left(\sigma_{x,y}\sigma_{x,y+1}+\sigma_{x,y}\sigma_{x+1,y}\right)$. 
The last category satisfies Peierls' condition which, heuristically, says that the energy cost of excitations above the ground state grows proportionally to their perimeter. This ensures the stability of the ground state phase at sufficiently small finite temperature. 
This is made rigorous in the context of Pirogov--Sinai theory which provides a precise formulation of Peierls' condition. We prove that if a model is equivalent to $k>0$ copies of the Ising model, then it satisfies Peierls' condition in the sense of Pirogov--Sinai theory, and exhibits a finite-temperature phase transition. 
The last class of models hence realizes classical self-correcting memories.

On a technical level, we build on Haah’s polynomial-ring formalism as a compact algebraic representation of the translation-invariant models considered here~\cite{haah_thesis}. In this language, local linear constraints are encoded by a matrix over a polynomial ring. The notion of equivalence introduced above becomes especially simple: it is implemented by elementary row and column operations on this matrix. As a result, proving equivalence reduces to showing that the matrix can be brought into a suitable normal form.

The rest of the paper is organized as follows. In \autoref{sec:setup}, we introduce the formal setup, including the polynomial-ring notation, the excitation-map description of translation-invariant models, the definition of fractal generators, and the version of Pirogov--Sinai theory that we use later. In \autoref{sec:equivalence}, we define algebraic equivalence and explain how coarse graining, row operations, and column operations act in this formalism.
In \autoref{sec:structure}, we prove the main structure theorem and derive the four classes in the classification. Finally, in \autoref{sec:conclusion}, we discuss how our classification provides an algebraic criterion for distinguishing different physical behaviours, its implications for the structure of the associated LDPC codes and the Bravyi--Poulin--Terhal bound, and how these conclusions may change in the absence of translational invariance.

\section{Formal Setup and Preliminaries\label{sec:setup}}

In this work, we study classical linear constraint models (LCM) on the square lattice whose interactions are translationally invariant and of finite range. We allow several variables per unit cell and several types of interaction terms. Concretely, let $\mathcal{L}=\mathbb{Z}^2$ denote the square lattice. At each site $x\in\mathcal{L}$, we place one or more Ising variables $\sigma_{x,a}\in\{\pm1\}$, where $a$ labels the different spin variables at that site. We write $\ell=(x,a)$ for such a spin. The Hamiltonian is given by Eq.~\eqref{eq:hamiltonian_intro1}, where $B^{(1)},\ldots,B^{(m)}$ denote the local constraints and $B_r^{(i)}$ their lattice translates.

For the purpose of this work, it is convenient to work directly on the infinite lattice $\mathbb Z^2$. Formally, infinite-volume lattice models are described by a collection of local potential terms
\begin{equation}\label{eq:potentials}
    \Phi := \{ \Phi_S \}_{S \Subset \mathbb Z^2},
\end{equation}
where \(S \Subset \mathbb Z^2\) means that \(S\) is a finite subset of \(\mathbb Z^2\). The potential can be used to assign (a set of) energies to a configuration \(\omega \). 
Configurations here are maps $\omega : \mathbb Z^2 \to \Omega_0$. We denote by $\Omega=\Omega^{\mathbb Z^2}_0$ the global configuration space.
The on-site configuration space $\Omega_0$ in principle can be any finite set, but we will take $\Omega_0 = \{0, 1\}^{\ncell}$ where $\ncell$ is the number of bits per lattice site. 
Potentials $\Phi_S : \Omega \to \mathbb R$ assign an energy to configurations which only depend on the value of $\omega$ on $S$.  
We consider the potential to be of finite range, i.e. there exists some $R \in \mathbb R$ such that \(\Phi_S = 0\) for all $\operatorname{diam}(S) > R$. 

Rather than assigning absolute energies to configurations (which would be ill-defined in an infinite system), one works with finite-volume restrictions of the Hamiltonian or, equivalently, with energy differences between configurations that differ only on finitely many sites. This framework provides a well-defined notion of ground state in the infinite system and is sufficient for all purposes considered in this work.

For a finite subset \(\Lambda \Subset \mathbb Z^2\),
we define the finite-volume Hamiltonian
\begin{equation}
    \ham\vert_\Lambda(\omega)
    =
    \sum_{S\cap \Lambda\neq \emptyset}
    \Phi_S(\omega).
\end{equation}

We also introduce a notion of relative energy. Two configurations
\(\omega\) and \(\eta\) are said to be \emph{equal at infinity} if \(\exists \Lambda \Subset \mathbb Z^2\) such that $\omega\vert_{\Lambda^c} = \eta\vert_{\Lambda^c}$ and write
\[
  \omega\overset{\infty}{=}\eta.
\]For such configurations, the relative Hamiltonian is defined by
\begin{equation}
   \ham(\omega\mid\eta)
   :=
   \ham\vert_\Lambda(\omega)
   -
   \ham\vert_\Lambda(\eta).
\end{equation}
Since the potentials are of finite range, this definition is independent of the specific choice of \(\Lambda\), as long as it contains all sites on which $\omega$ and $\eta$ differ. With this setup, we can define the notion of an infinite-system ground state.
\begin{definition}\label{def:ground_state}
A configuration \(\eta\) is an infinite-system ground state of \(\Phi\) if
\[
  \ham(\omega\mid\eta)\ge 0
\]
for every \(\omega\overset{\infty}{=}\eta\). We denote the set of ground states by \(g(\Phi)\).
\end{definition}
Intuitively, these are configurations where no local
change of variables decreases the energy.
In addition to ground states, one can also define a notion of (free) energy density.

\begin{boxeddef}[Free energy density]\label{def:free_energy_density}
    Let \(\Phi=\{\Phi_X\}_{X\Subset \mathbb Z^2}\) be a translation-invariant finite-range interaction, and let \(\Lambda\Subset \mathbb Z^2\) be a finite region. Fix a boundary condition \(\eta\) outside \(\Lambda\), and denote by \(\Omega_\Lambda^\eta\) the set of configurations in \(\Lambda\) compatible with \(\eta\).
The finite-volume Hamiltonian (energy) then is defined as
\[
\mathcal{H}_\Lambda^\eta(\omega)
:= \sum_{X:\, X\cap \Lambda \neq \varnothing} \Phi_X(\omega_\Lambda),
\qquad \omega\in\Omega_\Lambda^\eta.
\]
With the corresponding partition function
\[
Z_\Lambda^\eta(\beta)
:= \sum_{\omega\in\Omega_\Lambda^\eta} e^{-\beta H_\Lambda^\eta(\omega)}.
\]
Similarly, the finite-volume free energy is
\[
F_\Lambda^\eta(\beta)
:= -\frac{1}{\beta}\log Z_\Lambda^\eta(\beta).
\]
Finally, the free energy density of the infinite system is defined by
\begin{equation}\label{eq:f_density_def}
    f(\beta)
:= \lim_{n\to \infty}\frac{F_{B(n)}^\eta(\beta)}{|B(n)|}
= -\lim_{n\to \infty}\frac{1}{\beta|B(n)|}\log Z_{B(n)}^\eta(\beta).
\end{equation}
Here, $B(n)$ is the finite square of size $n$. This means that the free energy limit is taken along a sequence of increasing boxes.\footnotemark 
\end{boxeddef}

Note that the existence of the thermodynamic limit taken in \autoref{eq:f_density_def} is non-trivial. Theorem~6.79 of Ref.~\cite{FriedliVelenik2017} establishes that this limit exists and is independent of the boundary condition $\eta$. In fact, the theorem holds under weaker assumptions than those imposed here: it requires only that the interaction potential $\Phi$ be translation invariant and absolutely summable (see Ref.~\cite{FriedliVelenik2017}). The existence of this limit implies that all Gibbs states have the same free energy density.

\footnotetext{
Instead of taking a sequence of increasing boxes, we can more generally take any increasing sequence of regions $\Lambda$ that converges to $\mathbb{Z}^2$ in the sense of van Hove~\cite{vanHove1949}. Informally, this means that the regions $\Lambda$ can increase in any way, as long as their boundaries become negligible compared to their volume. This is discussed for the Ising model in Theorem~3.6 of Ref.~\cite{FriedliVelenik2017}. }

\subsection{Polynomial formalism for translation-invariant systems\label{sec:notation_poly}}

Since the models we study are translation invariant, it is convenient to encode lattice translations algebraically. To this end, we adopt Haah's Laurent-polynomial formalism \cite{haah_thesis,Haah_2013}.
The idea of this formalism is that local translation-invariant linear constraints can be identified as matrices over a Laurent ring, allowing a compact representation.
To introduce the formalism, we first consider a finite square torus of linear size $L$, where the correspondence between lattice variables and polynomials is most transparent. The infinite-volume formalism is then recovered by removing finite-size relations of the polynomial ring.

Naturally, one represents a configuration of variables by a binary vector $\vec a\in\F^{\ncell L^2}$, where \(\ncell\) denotes the number of bits associated with each lattice site. In this finite setting, the Hamiltonian in Eq.~\eqref{eq:hamiltonian_intro1}
can be written as
\begin{equation}
    \mathcal H_{\mathrm{phys}}
= |\Hf\vec a|+\rm const.,
\end{equation}
where \(\Hf\) is an \(mL^2\times \ncell L^2\) matrix over \(\F\),
\(\vec e=\Hf\vec a\) is the excitation vector, and
\(|\vec e|\) denotes the number of its nonzero entries. We call the matrix $\Hf$ the \emph{excitation map}.

We see that our models are linear since \(\Hf\) is a linear map. In particular, \(\Hf(x_1+x_2)=\Hf x_1+\Hf x_2\); that is, the syndrome of the symmetric difference of two states is simply the sum of their individual syndromes. Similarly, \(\Hf \vec 0=\vec 0\), so the `all up' state is always a ground state.

Translation invariance is conveniently encoded by identifying
\(\vec a\) with an \(\ncell\)-component vector over a polynomial ring $R_L$, $\vec\psi \in R_L^q$ with $R_L = \mathbb{F}_2[x, y] / (x^L-1, y^L-1)$. This choice of ring is natural because multiplication by \(x\) and \(y\) represents unit translations in the two lattice directions, while the quotient relations \(x^L=1\) and \(y^L=1\) encode periodic boundary conditions on the torus.
Note that naturally, $R_L^q\simeq \mathbb{F}_2^{qL^2}$.
For example, when \(\ncell=3\), we can write for a given $\vec a$
\begin{equation}
    \vec{\psi}_L=\begin{pmatrix}
       \sum_{i,j=0}^{L-1}a_{1ij}x^{i}y^{j} \\
        \sum_{i,j=0}^{L-1} a_{2ij} \, x^{i}y^{j}\\
        \sum_{i,j=0}^{L-1} a_{3ij} \, x^{i}y^{j}
    \end{pmatrix}
\end{equation}
where coefficients \(a_{kij}\in\mathbbm F_2\) are the components of \(\vec a\). 

The polynomial formalism provides a natural parametrization of translation-invariant operators. For example, the translation \(a_{\ell, i,j}\mapsto a_{\ell, i-1,j}\) is represented simply by multiplication by \(x\), i.e. \(\vec\psi_L\mapsto x\vec\psi_L\).

\begin{figure}
    \centering
    \includegraphics[width=0.5\linewidth]{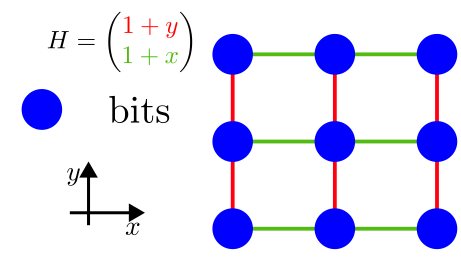}
    \caption{  An example of an Ising model written in the polynomial formalism.
    Bits reside on the vertices (blue dots).
    The local checks are highlighted in red and green. An element of the form \(1+y\) imposes a constraint between \((i,j)\) and \((i,j-1)\), not between \((i,j)\) and \((i,j+1)\).}
    \label{fig:setup_example_generic_geometry}
\end{figure}

Similarly, a translation-invariant excitation map is represented by an \(\mcell\times\ncell\) polynomial matrix, where \(\mcell\) denotes the number of local constraint types per unit cell. In particular, since $r=0\in B_0^{(i)}$ by convention, every row has $1$ (the exponent vector $0$) in the support of some entry. For the nearest-neighbour Ising model,
\begin{equation}
    H_L^{\rm Ising}
    =
    \begin{pmatrix}
        1+x\\
        1+y
    \end{pmatrix}.
\end{equation}
The first row represents a nearest-neighbour interaction in the \(x\)-direction between sites $(i,j)$ and $(i-1,j)$, contributing energy whenever \(a_{i,j}+a_{i-1,j}\neq 0\). The second row similarly corresponds to a nearest-neighbour interaction in the \(y\)-direction. This is illustrated in \autoref{fig:setup_example_generic_geometry}.

The infinite system is obtained by removing the finite size relations \(x^L=1\) and \(y^L=1\) from $R_L$, and introducing inverse translations (without the latter we would obtain a semi-infinite system). This means we work over the ring of Laurent polynomials
\[
\R=\Laurent.
\]

and the excitation map is an \(\R\)-linear map
\[
  H:\R^{\ncell}\to \R^m.
\]
Here, \(\R^{\ncell}\) describes finitely supported spin flips and \(\R^m\) describes finitely supported excitation patterns. A spin flip
\(p\in \R^{\ncell}\) is mapped to an excitation pattern
\(e=Hp\in \R^m\); the nonzero coefficients of \(e\) indicate the violated local constraints.

Notice that, if two configurations agree outside a finite region and one of them is a ground state, then their difference defines an element \(p \in \R^{\ncell}\), and the syndrome \(Hp\) encodes exactly the relative energy defined in Section~\ref{sec:setup} between the two infinite-size configurations.

The map \(H\) gives rise to three natural algebraic modules which will be of interest below. The module of local spin-flip symmetries is
\[
  \ker H \subseteq \R^{\ncell},
\]
so \(\ker H\neq 0\) means that there exists a nontrivial finitely supported spin flip that violates no local constraint. The module of locally creatable excitation patterns is
\[
  \im H \subseteq \R^m.
\]
We also define
\[
  \CH := \coker H = \R^m/\im H,
\]
which consists of equivalence classes of excitation patterns, where two patterns are equivalent if they can be locally deformed into one another.
If \(\CH=0\), then every finitely supported excitation pattern is locally creatable.

The module of local check redundancies is
\[
  \RH := \ker H^\dagger \subseteq \R^m,
\]
where each element of \(\RH\) specifies a finite product of interaction terms whose product is identically trivial.
Here, to define $^\dagger$, we use the involution
\[
  \antipode{x}=x^{-1},
  \qquad
  \antipode{y}=y^{-1},
\]
extended \(\F\)-linearly to \(\R\), and for a matrix \(A\) over \(\R\), define
\[
  A^\dagger := \antipode{A}^{\transpose},
\]
where the involution is applied entrywise.

\begin{example}[Properties of $H$ matrix for an Ising model]

Let us consider the Ising model, with
\[
H=\begin{pmatrix}1+x\\[2pt]1+y\end{pmatrix}.
\]
In this case, \(\ker H=\{0\}\). Indeed, for any vector \(v\in \ker H\), we need
\[
v(1+x)=0
\qquad\text{and}\qquad
v(1+y)=0.
\]
This is only possible for \(v=0\).

Now let us calculate \(\coker H\). The image of \(H\) is
\[
\im H
=
\left\{
\begin{pmatrix}
(1+x)f\\[2pt]
(1+y)f
\end{pmatrix}
:\ f\in \R
\right\}.
\]
Therefore,
\[
\mathcal{C}_H=\coker H
=
\R^2\Big/\R\begin{pmatrix}1+x\\[2pt]1+y\end{pmatrix}.
\]
Furthermore, one can actually show that \(\coker H\cong (1+x,1+y)\).
  Let us consider the redundancy module \(\mathcal{R}_H=\ker H^{\dagger}\). We have
\[
H^{\dagger}=\begin{pmatrix}1+\bar x & 1+\bar y\end{pmatrix}.
\]
Then
\[
\ker H^{\dagger}
=
\left\{
\begin{pmatrix}
(1+\bar y)r\\[2pt]
(1+\bar x)r
\end{pmatrix}
:\ r\in \R
\right\},
\]
 meaning that \(\ker H^{\dagger}\) is generated by $(1+\bar y, 1+\bar x)^T$. Now let us see why this gives local redundancies. The first check in \(H\) is \(1+x\), and the second check is \(1+y\). The vector
$(1+\bar y, 1+\bar x)^T$ tells us that the elementary square is redundant. Indeed, if we multiply the first check by its translate one site along the \(y\)-axis, and then multiply the second check by its translate one site along the \(x\)-axis, the product is the identity. In terms of spins, if we define
\[
B^{(1)}_{x,y}=\sigma_{x,y}\sigma_{x-1,y},
\qquad
B^{(2)}_{x,y}=\sigma_{x,y}\sigma_{x,y-1},
\]
then the square-loop relation is
\[
B^{(1)}_{x,y}\,
B^{(2)}_{x-1,y}\,
B^{(1)}_{x,y-1}\,
B^{(2)}_{x,y}
=1.
\]
Each spin appears twice, so the product cancels. Multiplying the generator $(1+\bar y, 1+\bar x)^T$ by any \(r\in \R\) can give any closed loop obtained by multiplying elementary squares.
\end{example}

Finally, we explain how the excitation map \(H\) determines the interaction potential \(\Phi\).
Each row \(i\in\{1,\dots,m\}\) of \(H\) defines a local constraint at the
origin, supported on a finite set \(B^{(i)}\Subset\mathbb Z^2\). 
The corresponding local interaction term \(\Phi_{B^{(i)}}\) is the indicator
that this constraint is violated:
\[
  \Phi_{B^{(i)}}(\omega)
  =
  \begin{cases}
    -1, & \text{if the \(i\)-th check is satisfied by \(\omega\),}\\
    1, & \text{if the \(i\)-th check is violated by \(\omega\).}
  \end{cases}
\]
The interaction terms at other lattice sites are obtained by translating
these local constraints. As noted earlier in Section~\ref{sec:setup}, if
$B^{(i)}=\{(x_1,a_1),\dots,(x_k,a_k)\}$, then
$B^{(i)}_{r}=\{(x_1+r,a_1),\dots,(x_k+r,a_k)\}$ where $B^{(i)}_{r}$ denotes the translate of $B^{(i)}$ by $r$. Here the label $a$ denotes the variable type, and $r\in \mathbb Z^2$ specifies position on the lattice. Translation invariance means that, for every \(r\in\mathbb Z^2\),
\[
  \Phi_{B^{(i)}_{r}}(\theta_{r}\omega)
  =
  \Phi_{B^{(i)}}(\omega),
\]
where \(\theta_{r}\omega\) denotes the configuration \(\omega\)
translated by \(r\).

Thus \(H\) induces a finite-range, translation-invariant set of
potentials
\[
  \Phi=\{\Phi_X\}_{X\Subset \mathbb Z^2}.
\]

The system is unfrustrated in the sense that there exist configurations
which simultaneously minimize all local interaction terms \(\Phi_X\); at least the all-spin-up configuration does so.
From here on, we denote the \(i\)-th local constraint at position
\(r\in\mathbb Z^2\) by
\[
  \Phi^{(i)}_{r}:=\Phi_{B^{(i)}_{r}}.
\]

\subsection{Fractal generators\label{sec:fractal_gen}}

To formalize, and algebraically show, the existence of self-similar excitations, we introduce the notion of a fractal generator following Haah \cite{haah_thesis}. We first give an algebraic definition, followed by a physical interpretation. In particular, we show that a fractal generator can be used to produce a self-similar family of excitations whose spatial extent grows while their energy remains constant. These excitations have an energy barrier logarithmic in their spatial size, which has been connected to glassy dynamics. Furthermore, we show that models without fractal generators have local redundancies, which can be represented as a free $R$-module. This, in turn, gives a natural Kramers--Wannier duality in the polynomial formalism.

\begin{boxeddef}
Let
\[
  H:\R^q\to \R^m
\]
be an excitation map. A fractal generator for \(H\) is a nonzero Laurent polynomial $f\in \R$
for which there exist
\[
  p\in \R^q, \qquad e\in \R^m,
\]
such that
\[
  Hp = f e,
\]
but
\[
  e\notin \im H.
\]
Equivalently, the class \([e]\in \CH\) is nonzero but is annihilated by multiplication by \(f\):
\[
  f[e]=0 \in \CH.
\]
\end{boxeddef}

\begin{remark}
Naturally, $f$ cannot be a unit (an invertible element) of the ring. Indeed, if $f$ were invertible, then from
\[
Hp = fe
\]
we would obtain
\[
e = f^{-1}Hp = H(f^{-1}p),
\]
so that $e \in \im H$, contradicting the assumption that $e \notin \im H$. Since the only units in $R$ are monomials, it follows that $f$ is not a monomial. 
\end{remark}

\begin{remark}
In this language, the existence of a fractal generator corresponds to nontrivial torsion in the constraint module $\CH$. That is, there exists a nonzero class $[e]\in\CH$ that cannot itself be generated by any finite local combination of the elementary relations, even though some nonzero polynomial multiple of $[e]$ can be generated locally.
\end{remark}

\begin{boxedprop}[Proposition 3.5.1 in \cite{haah_thesis}]\label{prop:coker_torsion_fractal}
Suppose $\coker H\neq 0$. Then, the following are equivalent:
\begin{enumerate}
    \item There does not exist a fractal generator.
    \item $\coker {H}$ is torsion-free.
    \item There exists $n>0$ such that
    \[
      R^{q} \xrightarrow{H } R^{m} \to R^{n}
    \]
    is exact.
\end{enumerate}
\end{boxedprop}

\begin{example}[Ising model has no fractal generator]
Let us consider \(H=(1+x,1+y)^T\). It is easy to see that \(H\) has no fractal generator. Indeed, if there were a fractal generator, then there would exist a vector \((a_1,a_2)^T\notin \im H\) such that \(f(a_1,a_2)^T\in \im H\) for some non-zero \(f\in R\), with \(a_1,a_2\in R\). In other words, there would exist \(g\in R\) such that
\[
f(a_1,a_2)^T=g(1+x,1+y)^T.
\]
However, since \(1+x\) and \(1+y\) are coprime, this is clearly impossible unless \((a_1,a_2)^T\in \im H\).

\end{example}
One can view the right-most element of the sequence above, $\R^n$, as the module describing local redundancies. In particular, in the absence of fractal generators, if $\ker H=0$ and $\coker H\neq 0$, one can show that $(m>q)$ and $n=m-q>0$.
Moreover,
\[
\ker H^\dagger \cong \R^n,
\]
so that there is an exact sequence
\[
\R^q \xrightarrow{\ H\ } \R^m \xrightarrow{\ G^\dagger\ } \R^n ,
\]
where \(G\) is the generator matrix of the module of local redundancies. Equivalently, the columns of \(G\) form a minimal set of $n=m-q$ vectors spanning \(\ker H^\dagger\).
In this setting, $G$ may be regarded as the Kramers--Wannier dual model to $H$, in the sense that it preserves the free energy density after the usual Kramers--Wannier transformation of temperature. Proofs of these statements are provided in Appendix~\ref{app:dual}.

Thus, in the absence of fractal generators, local redundancies are represented by a free finitely generated module. By contrast, when fractal generators are present, there exist  intrinsically non-local redundancies.
Consequently, there is no corresponding meaningful  Kramers--Wannier duality representation on the polynomial ring. In other words, the KW dual of a local Hamiltonian is itself local if and only if $\coker H$ is torsion-free.
We note that, while Proposition~\ref{prop:coker_torsion_fractal} is well known, the interpretation of $\ker H^\dagger$ as the module of local redundancies, together with the identification of $G$ as the matrix defining the KW dual model of $H$ within the polynomial-ring formalism, is original.

\begin{example}[Redundancies and exact sequence in the Ising model]
Let us consider \(H=(1+x,1+y)^T\). Since the redundancy module \(\mathcal{R}_H=\ker H^\dagger\) is generated by \((1+\bar y,\,1+\bar x)^T\), we set \(G=\bigl(1+\bar y,\ 1+\bar x\bigr)^T\). We claim that \(R \xrightarrow{\ H\ } R^2 \xrightarrow{\ G^\dagger\ } R\) is dual exact. In other words, we need to show that \(\ker H^\dagger=\im G\) and \(\ker G^\dagger=\im H\). The first statement holds by definition. For the second, since \(G^\dagger=(1+y,\ 1+x)\), we have
\[
\ker G^\dagger=\left\{\begin{pmatrix}
    (1+x)r\\ (1+y)r
\end{pmatrix}:\ r\in R\right\}=\im H.
\]
\end{example}

Now, we succinctly reformulate statements about the excitations in systems with fractal generators made in \cite{haah_thesis}.

\begin{boxedprop}[Fractal generators yield low-lying self-similar excitations \cite{haah_thesis}]\label{prop:fractal_excitations}
Let \(H\) be the excitation map of the system, and suppose the system admits a fractal generator \(f\).
Then, there exists an infinite sequence of excitations \(\{E_r\}_{r\ge 0}\) such that:

\begin{enumerate}

    \item The energy of \(E_r\) is \(\order{1}\), independent of \(r\).

    \item The distance $d_r$ between the two furthest violated constraints in $E_r$ grows exponentially with $r$. Here, distance is defined in the usual Euclidean sense, $d=\sqrt{x^2+y^2}$, where $x$ and $y$ denote the horizontal and vertical separations between the violated constraints, respectively.

    \item Each \(E_r\) is self-similar in the sense that \(E_r\) can be written as a linear combination of \(\Order{1}\) translated copies of \(E_{r-1}\).
  
    \item The energy barrier \(\Delta(E_r)\) to construct (or destroy) excitation $E_{r}$ is upper bounded by
\[
\Delta(E_r) = \order{r} = \order{\log d_r}.
\]

\end{enumerate}
\end{boxedprop}
\noindent
The full proof is provided in Appendix~\ref{app:fractal_gen}.

\begin{remark}
Numerically, we observe that there always exists a choice of excitation
for which the number of flipped bits in \(E_r\) grows exponentially with \(r\).
\end{remark}

\begin{figure}

    \centering
    \includegraphics[width=0.7\linewidth]{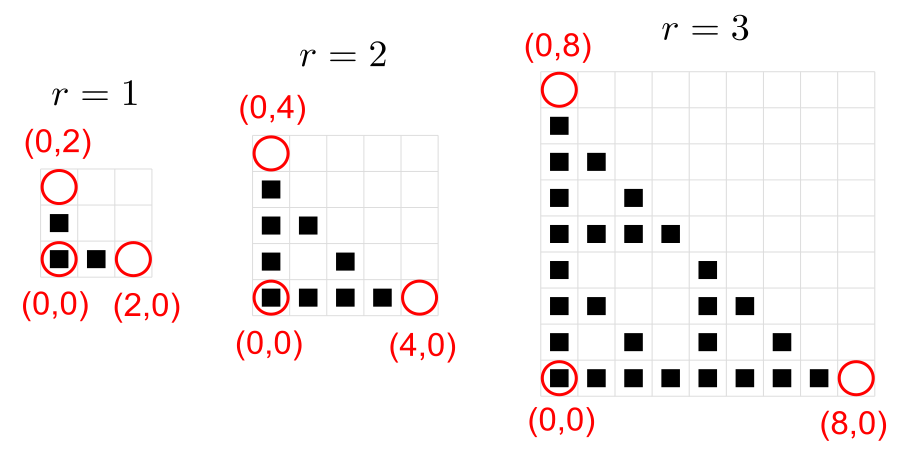}

    \caption{Low-lying excitations of the Newman--Moore model for $r=1,2,3$. Black squares denote bits with value $1$, while empty squares denote bits with value $0$. Red circles mark violated local checks, which occur at $(0,0)$, $(0,2^r)$, and $(2^r,0)$. The spatial extent of the excitation grows exponentially with $r$.}
\label{fig:newman_moore}
\end{figure}

\begin{example}[Newman--Moore]
Consider the classical Newman--Moore code \cite{Newman_Moore} as an example. For this code, the excitation map is $H = 1 + x + y$. Let $e = 1 \notin \im H$, as it is impossible to violate only one check without violating at least two others. Choosing $p = 1$, we then have $H p = f e$ with $f = 1 + x + y$, so that $f$ is a fractal generator. In Figure~\ref{fig:newman_moore}, we illustrate this fractal excitation.  It is straightforward to see how to construct $E_{r+1,e}$ from $E_{r,e}$ recursively: $f^{2^r} = 1 + x^{2^r} + y^{2^r}$. This means that, in order to construct $E_{r+1,e}$, we place $E_{r,e}$ excitations at positions $(0,0)$, $(2^r,0)$, and $(0,2^r)$ on the lattice. This recipe is easily generalized to any fractal generator, with the general construction given in Appendix~\ref{app:fractal_gen}.
\end{example}

\subsection{Pirogov--Sinai Theory}
We are generally interested in the finite-temperature thermodynamics of our models. At zero temperature, the infinite-system ground states defined in Definition~\ref{def:ground_state} may be viewed as distinct phases: they cannot be converted into each other by sequences of energy non-increasing, local moves. A natural question is whether these phases persist as distinct phases at finite temperature.

Pirogov--Sinai theory addresses this question by providing a sufficient condition for the existence of distinct finite-temperature phases: the so-called Peierls' condition.
The basic idea is that changing from one ground state to another requires creating domains of a competing ground state. If the energy cost of such domains grows proportionally to their perimeter, then each ground state remains thermodynamically stable at finite temperature, leading to distinct phases. Peierls' condition is an easy-to-check algebraic criterion that guarantees precisely this perimeter law.
We therefore give a brief introduction of Pirogov--Sinai theory, following Friedli and Velenik \cite{FriedliVelenik2017}.

We are dealing with translation-invariant potentials $\Phi$. That is, letting $\theta_{\vec t}$ denote a translation by $\vec t \in\mathbb Z^2$, we demand that
\begin{equation}
    \forall S \Subset \mathbb Z^2\,:
    \quad \Phi_{\theta_{\vec t} S}(\theta_{\vec t} \omega) = \Phi_{S}(\omega)
    \quad \forall \vec t \in \mathbb Z^2
\end{equation}
Similarly, we can define the set of periodic ground states of $\Phi$ demanding that for some set of integers \(\{I_k\}_{k=1}^d\) called the \emph{period} of \(\eta\)
\begin{equation}
    \theta_{I_k \vec e_k} \eta = \eta \qquad \forall k
\end{equation}
where $\vec e_k$ is a basis of $\mathbb Z^2$. We denote the set of periodic configurations by $\Omega^{\rm per}$, and $g^{\rm per}(\Phi) := g(\Phi) \cap \Omega^{\rm per}$, where $g(\Phi)$ is the set of ground states (see Definition~\ref{def:ground_state}).

The central result of Pirogov--Sinai theory is a sufficient condition under which (some of) these ground states are stable at finite temperature.

\begin{boxeddef}[Peierls' Condition]\label{def:peierls}
    A potential \(\Phi\) is said to satisfy Peierls’ condition if $g^{\rm per}(\Phi)$ is finite and \(\exists \rho > 0\) such that $\forall \eta \in g^{\rm per}(\Phi)$ 
        \begin{equation}
            \ham(\omega | \eta) \geq \rho \abs{\Gamma(\omega)} \quad \forall\omega \overset{\infty}{=}\eta
        \end{equation}
    \(\rho\) is called the Peierls’ constant, and $\Gamma(\omega)$ is the \emph{thickened boundary} of $\omega$.
\end{boxeddef}
Above, the thickened boundary is, informally, the number of sites on which $\omega$ differs from any periodic ground states, thickened by the range of the potentials. The formal definition is a bit technical and we provide it in Appendix~\ref{app:peirels_details}. We also only note informally that Peierls' condition is sufficient to guarantee the stability of each periodic ground state individually at finite temperature.
For a more detailed exposition, we refer the reader to Ref. \cite{FriedliVelenik2017}.

We will establish that Peierls' condition is satisfied for certain models studied here by a much simpler criterion, which applies in the frustration-free case. In this case, it suffices to inspect the set of configurations that minimize each potential term individually, that is the set of unfrustrated ground states.

\begin{boxeddef}\label{def:definition_gm}
The set of configurations minimizing each term of \(\Phi\) is
\begin{equation}
    g_m(\Phi)
  :=
  \{\omega\in \Omega \,;~ \Phi_S(\omega) = E_0(S)
  \quad \forall S \subset \mathbb Z^2\}.
\end{equation}
where
\begin{equation}
    E_0(S) := \min_\omega \Phi_S(\omega)
\end{equation}
We will refer to $g_m(\Phi)$ as a set of unfrustrated ground states.
\end{boxeddef}

Remarkably, in the case of translation invariance, one can relate unfrustrated and periodic infinite system ground states to Peierls' condition.

\begin{boxedlem}[Lemma 7.13 in \cite{FriedliVelenik2017}]\label{lemma:peierls}
Let $\Phi=\{\Phi_B\}_{B\Subset \mathbb Z^2}$ be a translation-invariant,
finite-range potential with finite on-site configuration space $\Omega_0$.
Then
\begin{enumerate}
    \item \(g_m(\Phi) \subset g(\Phi)\)
    \item If \(g_m^{\rm per}(\Phi) \neq \emptyset\) then 
        \(g_m^{\rm per}(\Phi) = g^{\rm per}(\Phi) \)
    \item If \(0 < \abs{g_m(\Phi)} < \infty\) then 
    \( g_m(\Phi) = g_m^{\rm per}(\Phi) = g^{\rm per}(\Phi)\)
    and $\Phi$ satisfies Peierls' condition.
\end{enumerate}
\end{boxedlem}

\begin{example}[Nearest-neighbor Ising model]
Consider the Ising model on $\mathbb Z^2$ with single-spin space \(
\Omega_0=\{\pm1\} \)
and potential
\[
\Phi_B(\omega)=
\begin{cases}
-\omega_i\omega_j, & B=\{i,j\},\ i\sim j,\\
0, & \text{otherwise}.
\end{cases}
\]
This is a translation-invariant finite-range potential with finite single-spin space. Here \(i\sim j\) denotes nearest-neighbour sites in \(\mathbb Z^2\). As noted in Section~\ref{sec:setup}, in our case the constraints are linear, so the all-zero state is always an unfrustrated ground state.

The local energy contribution $-\omega_i\omega_j$ is minimized precisely when
neighboring spins agree. Hence the only configurations minimizing every local
interaction are the two constant configurations
\[
\eta^+\equiv +1,
\qquad
\eta^-\equiv -1.
\]
Therefore
\[
g_m(\Phi)=\{\eta^+,\eta^-\}.
\]
By Lemma~\ref{lemma:peierls}, it follows that
\[
g^{\rm per}(\Phi)=g_m^{\rm per}(\Phi)
=\{\eta^+,\eta^-\},
\]
and the model satisfies Peierls' condition.

However, the full ground-state space \(g(\Phi)\) is larger: it also contains
nonperiodic interface states, for example configurations with a single infinite
domain wall separating a \(+\) phase from a \(-\) phase.
\end{example}

\section{Algebraic equivalence}
\label{sec:equivalence}

The goal of this paper is to classify all LCMs, and to do so it is necessary to have a notion of equivalence that preserves the key physical properties of the model. In this section, we define such a notion. We note that our definition of algebraic equivalence works in any number of dimensions.

The properties we wish to preserve are the ground-state structure, Peierls' condition, and the free energy density. We introduce an equivalence relation by specifying a set of allowed operations on the excitation map $H$: coarse graining, which enlarges the unit cell; elementary column operations, which correspond to a local relabelling of bit variables; and elementary row operations, which correspond to multiplication of local constraints. Coarse graining, being merely a redescription of the model with respect to a larger unit cell, leaves all physical properties unchanged.
We verify that column operations preserve the free energy density (Proposition~\ref{prop:column_operations}) and correlation functions up to a local transformation (Remark~\ref{rem:correlation_functions}), and that row operations preserve the ground-state manifold $g_m(\Phi)$ exactly (Proposition~\ref{prop:row_ops}). 
We show that all three operations preserve Peierls' condition (Proposition~\ref{prop:g_m}). In particular, they leave the number of unfrustrated ground states $|g_m(\Phi)|$ unchanged (Propositions~\ref{prop:row_ops}, \ref{prop:col_ops} and \ref{prop:g_m}), and Peierls' condition holds if (but not only if)
$|g_m(\Phi)|$ is finite and non-zero (Lemma~\ref{lemma:peierls}).

We begin by defining the equivalence relation between two models defined by excitation maps \(H\) and \(H'\). 

\begin{boxeddef}
Let \(H\in R^{m\times q}\) and \(H'\in R^{m'\times q'}\), where
\(R=\mathbb F_2[x^{\pm1},y^{\pm1}]\).
We say that the models defined by \(H\) and \(H'\) are \emph{algebraically equivalent},
and write \(H\sim H'\), if some matrix $X$ can be obtained from both \(H\) and $H'$ by a finite
sequence of:
\begin{enumerate}
    \item enlargement of the unit cell (coarse graining),
    \item elementary row operations,
    \item elementary column operations,
    \item addition or removal of a zero row.
\end{enumerate}
\end{boxeddef}

\begin{remark}
This relation is manifestly reflexive (take $X=H$) and symmetric by
construction. Transitivity holds because coarse-graining is directed: if
$X$ and $Y$ are both reachable from $H'$ (via possibly different
coarse-graining factors), a further joint coarse-graining of $X$ and $Y$ to
a common unit-cell size (e.g.\ the least common multiple of the two
factors) yields matrices related by row and column operations, which can
then be used to connect $H$ and $H''$ through a common refinement.
\end{remark}

\begin{remark}
Adding a zero row to $H$ is equivalent to introducing a trivial
constraint: one that involves no bits. Since such a constraint imposes
nothing, its addition or removal does not change the underlying
system, only the bookkeeping.
\end{remark}

\begin{example}[Coarse-graining by doubling the unit cell size]

Coarse-graining is understood algebraically as a change of variables. For example, if the
unit cell is enlarged by a factor of two in the \(x\)-direction while leaving
the \(y\)-direction unchanged, one introduces new translation variables
\[
x' = x^2, \qquad y' = y .
\]
Equivalently, \(R=\mathbb F_2[x^{\pm1},y^{\pm1}]\) is regarded as a module over
the subring
\[
R'=\mathbb F_2[(x')^{\pm1},(y')^{\pm1}]
   =\mathbb F_2[x^{\pm2},y^{\pm1}] .
\]
With this choice of coarse graining, \(R\) is a free \(R'\)-module with basis
\(\{1,x\}\). Hence every \(a(x,y)\in R\) decomposes uniquely as
\[
a(x,y)=a_0(x',y')+x\,a_1(x',y'),
\]
with \(a_0,a_1\in R'\). In the enlarged unit cell, this coefficient is therefore
represented as
\[
a(x,y)\longmapsto
\begin{pmatrix}
a_0(x',y')\\
a_1(x',y')
\end{pmatrix}.
\]
Equivalently, multiplication by \(x\) is represented on the \(R'\)-basis
\(\{1,x\}\) by the matrix
\[
x\longmapsto
\begin{pmatrix}
0 & x'\\
1 & 0
\end{pmatrix},
\]
while multiplication by \(y\) is represented simply by multiplication by
\(y'=y\). More generally, each entry of \(H\) is replaced by the corresponding
\(2\times 2\) matrix over \(R'\), thereby converting the original matrix over
\(R\) into a larger matrix over \(R'\). This larger matrix describes the same
model, but with respect to the enlarged unit cell.

\end{example}

\begin{remark}
Elementary row operations correspond to periodically replacing a local potential in $\Phi$ by the product of itself with another local potential in $\Phi$. 
Elementary column operations correspond to a local and periodic change of bit variables.
\end{remark}

To see this, note that all elementary row operations are generated by matrices of the form
\[
E^{\nu\mu}_{ij}(a)
=
\delta_{\nu\mu}+(1+b)\delta_{\nu\mu}\delta_{\nu i}
+
a\,\delta_{\nu i}\delta_{\mu j},
\qquad a,b\in \rm{Mon}(R),
\]
acting on \(H\) by left multiplication,
\[
H\longmapsto E_{ij}H
\] where $\rm {Mon}(R)$ are monomials in $R$.
Explicitly,
\[
(E_{ij}H)_{i\lambda}
=
bH_{i\lambda}
+
a\,H_{j\lambda},
\]
while all other rows remain unchanged. Thus the \(i\)-th constraint is replaced by
\[
\Phi_{ x}^{(i)} \longmapsto -\Phi_{ x+{b_{\rm pos}}}^{(i)}\Phi_{ x+a_{\rm pos}}^{(j)},
\]
for all lattice sites \( x \in \mathbb Z^2\), which is simply a multiplication of checks. Here \(a_{\rm pos},b_{\rm pos}\in \mathbb Z^2\) is the exponent vector of the monomial \(a,b\) and corresponds to translation by \(a,b\). Note that this overall minus sign simply reflects the convention that ground states minimize the potential; since this convention is fixed once and for all, we suppress the sign from the notation from here on and leave it implicit.

Furthermore, we note that these operations, suitably composed, include row swaps as well
as scaling a single row by a monomial, which simply corresponds to
translating the corresponding check by the exponent vector of the monomial.
Similarly, all elementary column operations are generated by matrices of the
same form acting on the right,
\[
H\longmapsto HE.
\]
If \(x\in R^q\), define
\[
x'=E^{-1}x.
\]
Then
\[
Hx = H(Ex') = (HE)x'.
\]
Therefore column operations correspond to
relabelling of the bit variables. Similarly, these operations, suitably composed, include column swaps as well as scaling a single column by a monomial, which simply corresponds to relabelling the corresponding bit variable by a translate, shifted by the exponent vector of the monomial.

\begin{remark}
Column operations do not change the image of excitations. Indeed, if
\(H'=HE\), then
\[
\im(H')
=
\{HEx:x\in R^q\}
=
\{Hy:y\in R^q\}
=
\im(H),
\]
since \(E\) is invertible.
\end{remark}

\begin{remark}[Column operations preserve correlation functions]\label{rem:correlation_functions}
Column operations preserve finite-temperature expectation values after the corresponding local change of variables. Let $H\mapsto HE$, with $E$ invertible, and write $x=Ex'$. Denoting by $\mathcal E_H(x)$ the energy of configuration $x$ in the model defined by $H$, we have $Hx=HEx'$, and hence $\mathcal E_H(x)=\mathcal E_{HE}(x')$. Given a finite-support observable $Q$ in the original variables, define the corresponding observable in the new variables by
\[
  Q'(x'):=Q(Ex').
\]
Then
\[
\begin{aligned}
\langle Q'\rangle_{HE}
&=
\frac{1}{Z_\Lambda(HE,\beta)}
\sum_{x'} Q'(x') e^{-\beta \mathcal E_{HE}(x')} \\
&=
\frac{1}{Z_\Lambda(HE,\beta)}
\sum_{x'} Q(Ex') e^{-\beta \mathcal E_H(Ex')} \\
&=
\frac{1}{Z_\Lambda(H,\beta)}
\sum_x Q(x)e^{-\beta \mathcal E_H(x)} \\
&=
\langle Q\rangle_H.
\end{aligned}
\]
Since $E$ is local, $Q'$ has finite support whenever $Q$ does. Moreover, since $E$ is invertible, it defines a one-to-one correspondence between observables in the two models under which their expectation values are identical. In particular, every correlation function in one model has a corresponding finite-support correlation function in the other with exactly the same dependence on separation, and hence the same asymptotic behaviour, such as exponential or power-law decay.
\end{remark}

\begin{proposition}[Row operations preserve the unfrustrated ground states]
\label{prop:row_ops}
Let \(\Phi\) be a finite-range, translation-invariant potential and let $H$ be the corresponding excitation map. 
Let \(\widetilde H\) be obtained from \(H\) by an elementary row operation; that is, for some \(1\leq i,j \leq m\) and \(a\in \rm Mon(R)\),
\[
\widetilde H_{r,k}=H_{r,k}+\delta_{ri}\, a\, H_{j,k},
\]
for any indices \(r,k\) in the matrix. Let \(\widetilde \Phi\) be the corresponding potential.
Then
\[
g_m(\widetilde{\Phi})=g_m(\Phi).
\]
\end{proposition}

\begin{proof}
Assume first that a configuration satisfies all local potentials $\Phi_B$ in \(\Phi\).
Then, for two potentials \(\Phi_B\) and \(\Phi_{B'}\), it also satisfies
their product \(\Phi_B \Phi_{B'}\). Hence, every configuration minimizing all potentials in \(\Phi\) also minimizes all potentials in \(\widetilde{\Phi}\), and
therefore
\[
g_m(\Phi)\subseteq g_m(\widetilde{\Phi}).
\]
Conversely, the row operation is invertible, since
\[
\Phi^{(i)}_{ x} = (\Phi^{(i)}_{ x}\Phi^{(j)}_{ x+ a_{\rm pos}})\Phi^{(j)}_{x+a_{\rm pos}}.
\]
for all lattice sites \(x \in \mathbb Z^2\), where \(a_{\rm pos}\in \mathbb Z^2\) is the exponent vector of the monomial \(a\).
Thus, if a configuration satisfies the transformed check \(\Phi^{(i)}_{ x}\Phi^{(j)}_{x+ a_{\rm pos}}\), as well as \(\Phi^{(j)}_{ x}\), then it also satisfies \(\Phi^{(i)}_{ x}\). So every configuration minimizing
all local terms of \(\widetilde{\Phi}\) also minimizes all local terms of
\(\Phi\), and therefore
\[
g_m(\widetilde{\Phi})\subseteq g_m(\Phi).
\]
Combining the two inclusions gives
\[
g_m(\Phi)=g_m(\widetilde{\Phi}).
\]
\end{proof}

\begin{proposition}
\label{prop:col_ops}
[Column operations preserve the number of unfrustrated ground states]
Let \(\Phi\) be a set of finite-range, translation-invariant potentials and let $H$ be the corresponding excitation map. 
Let \(\Tilde H\) be obtained from \(H\) by an elementary column operation, that is for some \(1\leq i, j \leq q\), and \(a \in \R\)
\[
    \Tilde H_{r, k} = H_{r, k} + \delta_{jk} \, a \cdot H_{ r,i}
\]
for any indices \(r,k\) in the matrix.
Let \(\Tilde \Phi\) be the corresponding potential.
Then
\[
|g_m(\widetilde{\Phi})|=|g_m(\Phi)|.
\]
\end{proposition}

\begin{proof}
Suppose $\vec x \in g_m(\Phi)$. Since an elementary column operation corresponds to a relabelling of the bits, the transformed configuration $\vec x' = E_{ij}(a)^{-1}\vec x$ belongs to $g_m(\widetilde{\Phi})$, where $E_{ij}(a)$ denotes the corresponding elementary column operation.

Thus, the column operation induces a bijection between $g_m(\Phi)$ and $g_m(\widetilde{\Phi})$. Since $E_{ij}(a)$ is invertible, this map is one-to-one, and the claim follows.
\end{proof}

\begin{proposition}
\label{prop:g_m}
Let \(H\) be an excitation map associated with local potential $\Phi$ and let \(\Tilde{H} \sim H\).  If $|g_m(\Phi)|$ is non-zero and bounded, both \(H\) and $\Tilde{H}$ satisfy Peierls' condition.
\end{proposition}

\begin{proof}
We label $\Phi$ and $\Tilde{\Phi}$ potentials associated with excitation maps $H,\Tilde{H}$ respectively.
Without loss of generality, we may assume that all coarse graining operations
are performed first, followed by all column operations, and finally all row
operations. 
Indeed, coarse graining only changes the underlying lattice scale,
while row and column operations act algebraically on the matrix representation.
Moreover, row and column operations commute, since for invertible matrices
\(E\) and \(F\),
\[
E(HF)=(EH)F,
\] where $E$ is a matrix performing row operations, and $F$ is a matrix performing column operations.

We now show that \(\lvert g_m(\Phi)\rvert\) is invariant under each of these
operations.
First, coarse graining only changes the description of the model by grouping
degrees of freedom into blocks, and hence does not change the cardinality of
\(g_m(\Phi)\). For a rigorous proof, see Section~7.2.5 of \cite{FriedliVelenik2017}.
Second, elementary column operations by proposition~\ref{prop:col_ops} leave \(\lvert g_m(\Phi)\rvert\) unchanged.
Third, by  proposition~\ref{prop:row_ops}, elementary row operations leave \(g_m(\Phi)\)
unchanged. It follows that
\[
\lvert g_m(\Phi)\rvert
=
\lvert g_m(\Tilde \Phi)\rvert.
\]

Now, the fact that both $H$ and $\Tilde{H}$ satisfy Peierls' condition follows directly from point 3 in Lemma~\ref{lemma:peierls}.
\end{proof}

\begin{boxedprop}
\label{prop:column_operations}
    Column operations do not change the infinite-system free energy density (Definition~\ref{def:free_energy_density}).
\end{boxedprop}

We sketch the proof here, and for the full detailed proof refer the reader to Appendix~\ref{app:peirels_details}.

Suppose that the excitation map $H'$ is obtained from $H$ by some column operations $E$, so that $H'=HE$. The matrix $E$ is invertible. Importantly, $E$ is a bijective change of variables on configurations: writing $x=Ex'$, we have
\[
H'x'=HEx'=Hx,
\]
so the configuration $x'$ of the model defined by $H'$ violates exactly the same checks as the configuration $x$ of the model defined by $H$. Now, interpreting $H,H'$ as excitation matrices over $\mathbb F_2$ for some finite region $\Lambda$, and similarly $x,x'$ as vectors over $\mathbb F_2$ describing states on $\Lambda$, we obtain
\[
Z_\Lambda(H',\beta)
=\sum_{x'}e^{-\beta|H'x'|}
=\sum_{x'}e^{-\beta|HEx'|}
=\sum_{x}e^{-\beta|Hx|}
=Z_\Lambda(H,\beta).
\]
Thus, in the bulk of $\Lambda$, the column operation $H\mapsto HE$ is merely a relabelling of the bit variables, and does not change the partition function or free energy density.

This argument sweeps several technical details under the carpet. To define the partition function, we must first restrict the system to a finite region, which introduces boundaries on which the change of variables $x=Ex'$ is no longer exact. We must also specify how the matrix $H$ over the polynomial ring is turned into a finite matrix over $\mathbb F_2$. Finally, we must show that the boundary contributions vanish when the system size is taken to infinity, so that the free energy density is indeed unchanged.

\section{The structure of translation-invariant linear constraint models in two dimensions}
\label{sec:structure}

In this section we prove the algebraic classification Theorem~\ref{thm:informal}, stated informally in the Introduction. The theorem states that for any 2D LCM at least one of the following is true: (1) the model has local symmetries, (2) the model is equivalent to a paramagnet, (3) the model has a fractal generator, or (4) the model is equivalent to  a finite number of copies of the Ising model. Of these, statement~(4) is the most technically challenging one to show. The proof develops the relevant algebraic criteria for each of the four categories in 
terms of $\ker H$ and $\coker H$, and then shows that if statements~(1)--(3) are all false, then~(4) is true.

In particular, models with local bit-flip symmetries~(1) correspond to $\ker H \neq 0$, 
which is easy to see since $\ker H$ represents the local solutions to $Hx=0$. 
Then we show that the paramagnet~(2) corresponds exactly to $\ker H=0$ and $\coker H=0$, and that 
equivalence can be achieved by column operations alone, meaning models in class~(2) 
have trivial thermodynamics. If $\ker H=0$ and $\coker H$ is nonzero with torsion, the model has 
a fractal generator~(3), as shown in Proposition~\ref{prop:coker_torsion_fractal}. What is left to show is that
if $\ker H=0$ and $\coker H$ is torsion-free, the model must satisfy~(4).

To show that~(4) holds when~(1)--(3) fail, we analyse the redundancy structure of 
models without fractal generators or local symmetries ($\ker H = 0$). As shown in Proposition~\ref{prop:coker_torsion_fractal}, the local redundancies of such models form a free $R$-module. In Lemma~\ref{lem:coarse_grain_annihilator_short} 
we prove a stronger statement: after appropriate coarse graining, we can construct ``string''-like operators which 
arise as products of local constraints in $\Phi$, the terms of our Hamiltonian.
In particular, this implies that any closed loop formed by multiplying such string 
operators is a redundancy of the system. This resembles, on a larger scale, exactly the redundancy structure of the Ising model.

Using the derived redundancy structure, we then prove in Lemma~\ref{lemma:H_sim_H_prime} that after coarse graining, we can apply appropriate row and column operations to reduce our model's excitation map $H$ to a system of decoupled Ising models and paramagnets. The number of copies of decoupled Ising models is then given by $k=\dim_{\F}\Tor\coker H^{\dagger}$.
Finally, since Peierls' condition is preserved by equivalence, this implies that models satisfying~(4) with $k>0$ exhibit a finite temperature phase transition.

The structure of the proof is very similar to the equivalence relation established for the topological stabilizer codes. For topological stabilizer codes, Bombin et al. \cite{Bombin_2012,Bombin_2014} show that by coarse graining one can obtain string-like operators. In their case, the endpoints of such operators carry anyons, which they show are the same as in the copies of the toric code. In our classical case, string-like operators uncover the redundancy structure.

The similarity between quantum and classical models is not accidental: it comes from the fact that both topological CSS codes and classical models without fractal generators can be described by a dual exact sequence of free $R$-modules. In the quantum case, the maps in this sequence are the excitation maps for $X$- and $Z$-Pauli operators, while in the classical case the sequence is generated by the excitation map $H$ together with the redundancies of the model \cite{goodldpc_codes_i,good_ldpc_codes_2,yin_lucas_2025,deroeck_khemani_li_odea_rakovszky_2025,lavasani_gullans_albert_barkeshli_2024}. In both settings, two models are considered equivalent once we allow the operations that preserve dual exactness of the sequence, namely row and column operations. In the quantum case these operations correspond to Clifford transformations and redefinitions of stabilizer generators; in the classical case, to redefinitions of local constraints or bit variables. More details on the analogy between the quantum and classical models are given in Appendix~\ref{app:analog}.

Since we know that models with $\ker H \neq 0$ have local symmetries, we turn to models with $\ker H=0$.
We begin by formally proving that models satisfying $\ker H=0$ and $\coker H=0$ are equivalent to a paramagnet.
\begin{lemma}
\label{lemma:paramagnet}

Consider a two-dimensional translation-invariant finite-range LCM with excitation map
\[
H : \R^q \to \R^m, \qquad \R=\F[x^{\pm1},y^{\pm1}].
\]
and let $\ker H=0$ and $\coker H=0$.
Then, the model is, up to a local and periodic relabelling of bit variables \((\{\omega_j\}\to\{\tau_j\})\), equivalent to a trivial paramagnet, i.e. local checks become
\[
 \Phi^{(i)}_{\vec x}(\tau)=-\tau^{i}_{\vec x}.
\]
\end{lemma}

\begin{proof}
Since \(\coker H=0\), the map \(H:\R^q\to\R^m\) is surjective. Since \(\ker H=0\), it is injective. Hence \(H\) is an isomorphism of \(\R\)-modules. Therefore
\[
  \tau = H\sigma
\]
defines a bijective local change of variables \(\{\omega_j\}\to\{\tau_j\}\). In these variables, each check of the original model is one of the new variables, so
\[
   \Phi^{(i)}_{\vec x}(\tau)=-\tau^{i}_{\vec x}
\]
which is the trivial paramagnet. We note that this proof works for any number of dimensions.
\end{proof}
\begin{remark}
If $\ker H=0$ and $\coker H=0$, then by Lemma~\ref{lemma:paramagnet} and Proposition~\ref{prop:column_operations} the free energy density is given by $f=-\beta^{-1} q \log \mathcal{Z}_1$, where $\mathcal{Z}_1=1+e^{-\beta}$ is the partition function of the trivial paramagnet. Alternatively, if we consider $J_i \neq 1$ in \eqref{eq:hamiltonian_intro1}, then $f=-\beta^{-1} \sum^{q}_{i=1} \log \mathcal{Z}_1(J_i)$, with $\mathcal{Z}_1(J_i)=1+e^{-\beta J_i}$.
For general algebraic equivalence, the free-energy density need not be preserved, but since we are using only column operations, we can write an exact expression for the free energy density.
\end{remark}

We have so far considered models with $\ker H\neq 0$ as well as those with $\ker H=0$ 
and $\coker H=0$. Since models with $\ker H=0$ and with torsion in $\coker H$ have fractal generators, we turn to the category of models with $\ker H=0$ and no fractal generator ($\Tor\coker H=0$). 
In particular, we characterize the structure of their redundancies in the following lemma.

\begin{boxedlem}[Blockwise coarse-grained annihilator]
\label{lem:coarse_grain_annihilator_short}
Let $H$ be an excitation map in two dimensions that does not admit a fractal generator, and with $\ker H=\{0\}$ and $\Tor{\coker H^{\dagger}}\neq 0$. 
Then, there exists a finite coarse-graining
\[
    R'=\mathbb F_2[x'^{\pm1},y'^{\pm1}]
    \subset R,
    \qquad
    x'=x^b,\quad y'=y^b,
\]
such that for the coarse-grained matrix \(H^\dagger_{\mathrm{coarse}}\), 
\[
    \operatorname{ann}_{R'}
    \operatorname{coker}H^\dagger_{\mathrm{coarse}}
    =
    (1+x',1+y').
\]
where $\operatorname{ann}_{\R'}$ is the annihilator over the ring  $\R'$ (see definition ~\ref{def:annihilator}).
\end{boxedlem}

\begin{remark}
Originally, \(H^{\dagger}\) is an \(  \ncell\times \mcell\) matrix over \(R\). After coarse graining by \(b\) in each spatial direction, \(H^\dagger_{\mathrm{coarse}}\) becomes a \(b^2\ncell \times b^2\mcell\) matrix over \(R'\).
\end{remark}

The detailed proof is provided in the appendix~\ref{sec:detailed_proof_algebraic_statement}. Here we explain the physical meaning of this statement. The columns of $H^{\dagger}$ represent the local constraints of the model. Thus, $v\in\im H^{\dagger}$ represents a constraint that is a product of the local constraints of the model. We refer to any such constraint as a \emph{valid constraint} of the model. Now suppose that $p$ is a vector such that $H^{\dagger}p=0$. The vector $p$ specifies a collection of local constraints whose symmetric difference is trivial. Hence, as discussed in Section~\ref{sec:setup}, $p$ represents a redundancy among the local constraints.

\begin{figure}

    \centering
    \includegraphics[width=\linewidth]{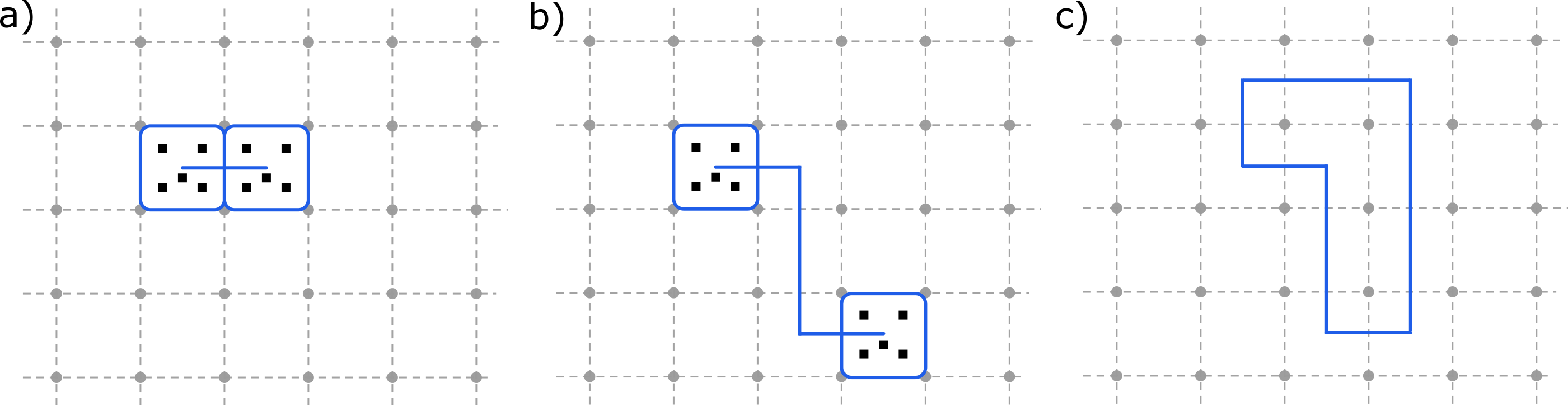}

    \caption{
    Figure (a) illustrates the following. Take any set of bits within a single coarse unit cell and translate it by one coarse unit cell. The product of the original pattern with its translate defines a valid local constraint, meaning a constraint that can be expressed as a product of local constraints in \(\Phi\), which define the model.
    Figure (b) illustrates that, by repeated translation and multiplication, a valid constraint is supported on \emph{any} string whose two ends carry
    the same bit configuration. Consequently, any product of such strings that forms a loop becomes a trivial check. 
    Figure (c) represents the fact that any closed loop gives a trivial check. In other words, any closed loop is a redundancy. This is the same redundancy structure as in the Ising model.
    }
    \label{fig:supercell}
\end{figure}

Since \[\operatorname{ann}_{R'}
\operatorname{coker}H^\dagger_{\mathrm{coarse}}=(1+x',1+y'),\]
for any pattern $e\in (R')^{b^2q}$, we have $(1+x')e,(1+y')e\in\im H^\dagger_{\mathrm{coarse}}$.
Here, $x'e$ denotes the translation of $e$ by one coarse-grained unit cell in the $x'$-direction. Thus, $(1+x')e=e+x'e$ represents the symmetric difference of the original pattern $e$ and its translated copy $x'e$, as illustrated in \autoref{fig:supercell}a). Since $e+x'e\in\im H^\dagger_{\mathrm{coarse}}$, it is a product of the local constraints of the model. The same interpretation holds for translations in the $y'$-direction.

The identities can be combined successively along a path. For example, along a straight path of length \(\ell\) in the \(x'\)-direction,
\[
\sum_{j=0}^{\ell-1} x'^j(1+x')e
=
(1+x'^\ell)e.
\]
The copies of $e$ at intermediate positions appear twice and therefore cancel over $\mathbb{F}_2$, leaving the pattern $e$ only at the two endpoints of the path, as illustrated in \autoref{fig:supercell}b). 
By combining this together with the corresponding identity for a path in the $y'$-direction, we may obtain, for any pattern $e$,  a product of checks along an arbitrary coarse-grained lattice path such that its support is exactly two copies of $e$ at the endpoints of the path.
In summary, \emph{any} such `string-like' product of checks is a valid constraint of the model.

Since any string-like product of checks is a valid constraint, we can close the string and form a loop. In this case there are no endpoints, and the resulting constraint is trivial. Hence, any closed coarse-grained loop represents a \emph{redundancy} among the local constraints, as illustrated in \autoref{fig:supercell}c). In other words, \emph{any} closed coarse-grained product of checks is an element of $\ker H_{\rm coarse}^{\dagger}$.

Note that the coarse-grained redundancy structure is exactly that of the two-dimensional Ising model, where the valid constraints are forced to have support of even size, and are obtained as products of edges. That is, the valid constraints are generated from the checks $1+x$ and $1+y$ and redundancies correspond to closed elementary loops on the lattice.

In general, Lemma \ref{lem:coarse_grain_annihilator_short} allows for two kinds of valid constraints: the extended string-like products of local constraints discussed above, as well as constraints that are already valid within a single coarse-grained unit cell. The latter are purely local, or \emph{paramagnetic}, that is
\[
e_i \in \im H^\dagger_{\mathrm{coarse}},
\]
where $e_i$ denotes the standard unit vector with a $1$ in the $i$-th entry and $0$ in all other entries.

\begin{remark}
We note that Lemma~\ref{lem:coarse_grain_annihilator_short} has no direct three-dimensional analogue. This is why our classification applies only in two dimensions. Under stronger assumptions than just translation-invariance, however, analogous structural results do exist in higher dimensions: a large class of translation-invariant topological stabilizer codes in any dimension was recently shown to be equivalent to copies of toric codes~\cite{li2026classification_any_d}.
\end{remark}

\begin{remark}
For codes with $\ker H=0$ and $\Tor \coker H^{\dagger}=0$, we have 
$\coker H^{\dagger}=0$, so the cokernel of $H^{\dagger}$ is trivial. This means that 
$\im H^{\dagger} = R^q$, so that $e_i \in \im{H^{\dagger}}$ for all $i$. In other 
words, all checks are paramagnetic. Then it is easy to see that $H$ can be made into 
a paramagnet by row and column operations alone. For details see Lemma~\ref{lemma:paramagnet_algebraic} in appendix~\ref{sec:detailed_proof_algebraic_statement}.
\end{remark}

The structure of redundancies described by Lemma~\ref{lem:coarse_grain_annihilator_short} 
allows us to establish the equivalence of models with no fractal 
generators or local symmetries to copies of the Ising model, as formalized in the following Lemma.
\begin{boxedlem}
\label{lemma:H_sim_H_prime}
Let $H$ be an excitation map without fractal generator, and with $\ker H=\{0\}$.
Then the corresponding model is algebraically equivalent to a finite number $k\geq 0$ of decoupled copies of the two-dimensional Ising models and paramagnets:
\[
H\sim H'= I_{l} \oplus \overset{k}{\bigoplus}\begin{pmatrix}
    1+x\\
    1+y
\end{pmatrix} 
\]
where $I$ is identity matrix with some integer $l$, and $k$ is the dimension of the torsion module of $\coker H^{\dagger}$.
\end{boxedlem}

The proof is rather technical, and we present it in Appendix~\ref{sec:detailed_proof_algebraic_statement}. After showing the equivalence of the model to copies of the Ising model, we can now also show that all such models satisfy Peierls' condition.

\begin{proposition}

\label{lemma:ising_model_peierels}
    Let $H$ be an excitation map without fractal generator, and with $\ker H=\{0\}$. Then the model described by $H$ satisfies Peierls' condition.
\end{proposition}
\begin{proof}
We label by $\Phi$ and $\Phi'$ the local potentials corresponding to $H$ and $H'$ respectively.
By Lemma~\ref{lemma:H_sim_H_prime}, we see that $H\sim H'$, where $H'$ is finite number of decoupled copies of two-dimensional Ising models and paramagnets. For $H'$, $g_m(\Phi')$ contains finite non-zero number of elements, and so by Proposition~\ref{prop:g_m}, $H$ satisfies  Peierls' condition.
\end{proof}

Now, our main result follows using Lemma~\ref{lemma:H_sim_H_prime}.
\begin{boxedthm}[Algebraic classification theorem]\label{theorem:main_thm}
For every two-dimensional translation-invariant finite-range unfrustrated LCM, one of the following is true
\begin{enumerate}[label=(\roman*)]
  \item The model has a local spin-flip symmetry.
  \item The model is equivalent to a paramagnet under column operations only. Hence, its free energy density is the same as that of a paramagnet.
  \item The model admits a fractal generator.
  \item The model is algebraically equivalent to a finite number $k\geq 0$ of independent copies of the two-dimensional Ising model and paramagnets. This implies in particular that the model satisfies Peierls' condition in the sense of Pirogov--Sinai theory (Definition \ref{def:peierls}). 
\end{enumerate}

\end{boxedthm}

\begin{proof}
If $\ker H \neq \{0\}$, then the model has a local spin-flip symmetry, so (i) holds.

Assume now that $\ker H = \{0\}$. We distinguish three cases according to $\coker H$:

\begin{enumerate}
    \item If $\coker H = 0$, then the result follows from Lemma~\ref{lemma:paramagnet}, and we obtain (ii).

    \item If $\coker H \neq 0$ and has torsion, then Proposition~\ref{prop:coker_torsion_fractal} implies that the model admits a fractal generator, so (iii) holds.

    \item If $\coker H \neq 0$ and is torsion-free, then by Proposition~\ref{lemma:ising_model_peierels} and Lemma~\ref{lemma:H_sim_H_prime}, the model is algebraically equivalent to a finite number of independent copies of the two-dimensional Ising model and paramagnets. In particular, it satisfies Peierls' condition, so (iv) holds.
\end{enumerate}

These cases exhaust all possibilities, so one of (i)--(iv) must hold.
\end{proof}

Finally, we consider the thermodynamic implications of condition~(4), showing that 
models with $k = \dim_{\mathbb{F}} \operatorname{Tor}(\coker H^\dagger) > 0$ must 
exhibit a finite temperature phase transition.
\begin{boxedthm}
\label{thm:thermodynamics}
Let \(H\) be an excitation map with no fractal generators, satisfying
\(\ker H=\{0\}\) and \(k=\dim_{\F}\Tor(\coker(H^\dagger))\). 
\begin{enumerate}
    \item After a translation-invariant redefinition of the checks by products of translates, the free energy density of the infinite system defined by \(H\) agrees with that of a system built from \(k\) copies of the two-dimensional Ising model together with decoupled paramagnetic degrees of freedom.
\item If $k>0$, the model undergoes a finite-temperature phase transition in the sense of Gibbs-state non-uniqueness.
\end{enumerate}

\end{boxedthm}
The proof is shown in detail in Appendix~\ref{sec:perls_arg}.

\begin{remark}
Any model in this class can be mapped, by a change of variables, to a model whose codespace has the same basis as a collection of decoupled Ising models and paramagnets. Since this transformation is only a change of variables, it does not change the free energy (or the correlation functions, up to a local transformation). Therefore, any thermodynamic phase realized in this class can be represented by a model whose codespace admits a basis of non-overlapping Ising-model copies and paramagnets. Conversely, to obtain any thermodynamic phase in this class, we can start from decoupled Ising models and paramagnets and obtain the corresponding model by multiplying their checks.
\end{remark}

\section{Conclusion}\label{sec:conclusion}
In this paper, we presented a classification of translation-invariant linear constraint models in two dimensions. To this end, we represented the models by matrices over polynomial rings and introduced a notion of algebraic equivalence between them. Two models are algebraically equivalent if their matrix representations can be related by row and column operations, together with enlargement of the unit cell. This equivalence has important physical consequences: we showed that it preserves the unfrustrated ground states as well as certain thermodynamic properties, such as Peierls' condition. We then used this framework to show that every LCM in two dimensions belongs to at least one of four equivalence classes: a local spin-flip model, a paramagnet, a model with a fractal generator, or decoupled copies of the Ising model.

Our results parallel the classification of translation-invariant topological quantum stabilizer codes in two dimensions \cite{Bombin_2012,haah_thesis}, where any such code is shown to be equivalent, via a finite-depth Clifford circuit, to a finite number of copies of the toric code. Their classification and ours share the same underlying structure: in both, the model is represented as a dual exact sequence of free modules over a polynomial ring, and equivalence is defined by row and column operations on the matrix that generates it. Both classifications are also restricted to two dimensions because the key technical step, Lemma~\ref{lemma:H_sim_H_prime}, relies on a normal form for matrices over the two-variable Laurent polynomial ring, and we are not aware of a direct analogue for rings with more variables. This does not rule out a higher-dimensional classification under additional assumptions: indeed, a large class of translation-invariant topological stabilizer codes in any dimension was recently shown to be equivalent to copies of toric codes~\cite{li2026classification_any_d}.

This classification also has important physical implications. Linear constraint models support a remarkably wide range of physical behaviour depending on the details of their interactions, including conventional symmetry-breaking transitions, deconfined gauge theories, classical spin liquids, and fracton-like phases. Our classification gives a simple recipe to identify the physical behaviour of a given model, computable from algebraic properties of the excitation map alone.

The classification also constrains the coding-theoretic properties of these models, viewed as translation-invariant low-density parity-check (LDPC) codes, or XORSAT Hamiltonians, whose ground states form the codespace. Recall that such a code is specified by parameters $[n,k,d]$: the number of physical bits, the number of encoded logical bits, and the code distance, i.e.\ the minimum number of bits that must be flipped to move between distinct ground states. 
Placing our models on an $L\times L$ torus, a model with a local spin-flip symmetry has local codewords, with parameters $[\order{L^2},\order{L^2},\order{1}]$, while a model equivalent to $k>0$ decoupled copies of the Ising model has parameters $[\order{L^2},\order{1},\order{L^2}]$; the trivial paramagnetic case has $k=0$. Of these classes, only the first saturates the classical Bravyi--Poulin--Terhal bound in two dimensions, $k\sqrt{d}=\order{n}$ \cite{BPT}, and it does so in the trivial way with $d=O(1)$.

Our classification therefore implies that any translation-invariant two-dimensional code non-trivially saturating the Bravyi--Poulin--Terhal bound (e.g. with parameter scaling $[\order{L^2},\order{L},\order{L^2}]$ \cite{Yoshida_storage_2013,Nixon_Brown_2021}) must have a fractal generator. Because fractal generators give rise to self-similar low-energy excitations with a logarithmic energy barrier (Proposition~\ref{prop:fractal_excitations}), this in turn suggests that the corresponding codewords inherit a similar self-similar structure, making it hard to see how such a code could achieve $d=\order{L^2}$. In fact, during completion of this manuscript we became aware of independent work by O'Dea showing exactly this \cite{odea2026_ti_code_parameters}.

A more detailed study of the code-space structure of models with a fractal-generator, including the precise relationship between fractal generators and code distance, is left to future work. It would also be interesting to understand which of the structural results derived here survive once translation invariance is relaxed, and in particular whether its absence permits two-dimensional codes that saturate the Bravyi--Poulin--Terhal bound while having an $\order{L}$, rather than logarithmic, energy barrier. Given the recent results in Ref.~\cite{li2026classification_any_d}, and the fact that our notion of equivalence readily generalizes to arbitrary finite dimension, it would be interesting to generalize the classification here (partially) to any finite dimensions.

\section*{Acknowledgements}
We thank Maximilien MacKie, Vedika Khemani, Akshat Pandey, Beni Yoshida, {\L}ukasz Fidkowski, and Steven H.~Simon for valuable discussions. We are especially grateful to Maximilien MacKie for many helpful discussions about algebraic geometry. We also thank Steven H.~Simon for detailed comments on the manuscript.

\paragraph{Funding information}
D.P. acknowledges financial support from the Leverhulme Trust International Professorship Grant No. LIP-202-014 and the Clarendon Fund, University of Oxford.
B.P. is supported by a Leverhulme-Peierls fellowship at the University of Oxford, via Grant Number LIP-202-014, and by the Alexander von Humboldt Foundation through a Feodor-Lynen fellowship.

\begin{appendix}

\section{Polynomial rings and algebraic geometry}

In this appendix, we collect some basic algebraic definitions not provided in the main text and give a brief overview of the relevant technical background.
Subsections~\ref{sec:ideal} and~\ref{sec:det} are not necessary for understanding the physical picture developed in the main text, but are needed for the proof of Lemma~\ref{lem:coarse_grain_annihilator_short}.

We begin with the general definition of a ring before specializing to the Laurent polynomial ring used throughout the paper.
\begin{definition}[Ring]
A \textbf{ring} \(R\) is a set equipped with two binary operations: addition \((+)\) and multiplication \((\cdot)\), satisfying the following properties:
\begin{enumerate}
    \item \((R, +)\) is an abelian group with additive identity \(0\).
    \item Multiplication is associative: \(a(bc) = (ab)c\) for all \(a,b,c \in R\).
    \item Multiplication distributes over addition:
    \[
        a(b+c) = ab + ac \quad \text{and} \quad (a+b)c = ac + bc \quad \text{for all } a,b,c \in R.
    \]
\end{enumerate}
\end{definition}
A ring can be thought of as a (slight) generalization of a field. A field is a commutative ring with unity in which every nonzero element has a multiplicative inverse. In general, rings need not have a multiplicative identity,
and nonzero elements need not be invertible. 
Throughout this paper, all rings are assumed to be \emph{unital and commutative}: unital, meaning they possess a multiplicative identity, and commutative, meaning $ab=ba$ for all $a,b\in \R$.

Unless otherwise specified, we work over the Laurent polynomial ring
\[
    \R=\mathbb F_2[x^{\pm1},y^{\pm1}].
\]
This is the ring of finite \(\mathbb F_2\)-linear combinations of monomials \(x^a y^b\) with \(a,b\in\mathbb Z\). 
In the main text, \(x\) and \(y\) are interpreted as unit translations on an infinite square lattice.

 The ring $R$ has a multiplicative identity, $x^0 y^0 = 1$, and all monomials \(x^a y^b\) are \textbf{units} in \(\R\), meaning that they have multiplicative inverses, \(x^{-a}y^{-b}\). These are the only units in \(\R\). In particular, \(\R\) is not a field since not all nonzero elements are invertible.

\subsection{Modules and Torsion}

A module can be thought of as a generalization of a vector space, which is defined over a field, to a similar structure defined over rings. That is, the entries of vector are elements of a ring rather than a field. We give the formal definition below.
\begin{definition}[Module]
Let \(\R\) be a unital commutative ring.
An \(\R\)-module is an Abelian group \(M\) together with a scalar multiplication \(\R \times M \to M\) satisfying
\[
r(m+n)=rm+rn,\qquad (r+s)m=rm+sm,\qquad (rs)m=r(sm),
\]
and
\[
1m=m
\]
for all \(r,s\in\R\) and \(m,n\in M\).
\end{definition}
We note that, strictly speaking, this is the definition of a \emph{left} module, since multiplication by a ring element proceeds from the left. One can similarly define a \emph{right} module mutatis mutandis, by replacing left multiplication $r(m+n)$ with right multiplication $(m+n)r$, for $r \in R$ and $m, n \in M$, where $M$ is the module. However, since we are dealing with commutative rings throughout this paper, left and right modules coincide, and we will simply refer to $M$ as an $R$-module.

Elements of a module can be represented as vectors of elements of $R$. Any linear map \(H:\R^q \to \R^m\) similarly can be represented by a \(m\times q\) matrix with entries in \(\R\). We define the kernel, image, and cokernel of a linear map by
\[
\ker H=\{v\in \R^q \mid Hv=0\},
\]
\[
\im H=\{Hv\mid v\in \R^q\},
\]
and
\[
\operatorname{coker}H=\R^m/\im H,
\]
respectively. The last object, called the cokernel, intuitively measures the failure of \(H\) to be surjective. It is easy to see that all three objects are $R$ modules.

We now turn to the notions of torsion and annihilators.

\begin{definition}[Torsion submodule]
Let \(M\) be an \(R\)-module, where $R$ is a unital commutative ring. An element \(m\in M\) is called a \textbf{torsion element} if there exists a nonzero element \(r\in R\setminus \{0\}\) such that
\[rm=0.\]
It is easy to see that the set of all torsion elements is a submodule of $M$, and this is called the \textbf{torsion submodule} of \(M\) denoted by \(\Tor(M)\).
\end{definition}
\begin{remark}
We say that an \(R\)-module \(M\) has \textbf{torsion} if \(\Tor(M)\neq\{0\}\). If \(\Tor(M)=\{0\}\), then \(M\) is said to be \textbf{torsion-free}.
\end{remark}

\begin{example}
For \(H=(1+x)\), denote the class of \(g\in R\) 
in \(\coker H\) by
\[
[g]=g+\im H.
\]
Then \(\coker H\) has torsion, since
\[
(x+1)[1]=0.
\]
By contrast, the module \(\R^n\) is torsion-free.
\end{example}

Torsion elements are elements that are annihilated by a nonzero element of $R$. Conversely, one can inspect the set of nonzero elements that annihilate all of $M$, called the annihilator.
\begin{definition}[Annihilator]\label{def:annihilator}
Let $M$ be a module over a commutative, unital ring $R$. The \textbf{annihilator} of \(M\) is the set
\[
\operatorname{ann}_R(M)=\{r\in R \mid rm=0 \text{ for all } m\in M\}.
\]
\end{definition}
\begin{remark}
If $\operatorname{ann}_R(M) \neq \{0\}$, then $M = \operatorname{Tor}(M)$: any nonzero $r \in \operatorname{ann}_R(M)$ satisfies $rm = 0$ for every $m \in M$, so every element of $M$ is a torsion element.
\end{remark}

\subsection{Ideals, quotient rings, and Krull dimension}
\label{sec:ideal}

We next introduce ideals, which allow us to define quotient rings and, subsequently, Krull dimension. Quotient rings can be used to describe finite systems with periodic boundary conditions, while the concept of Krull dimension allows us to make precise statements about their ground-state degeneracy. We begin with the formal definition of an ideal.

\begin{definition}[Ideal]
Let \( \R \) be a unital, commutative ring. A subset \( I \subseteq R \) is called an \textbf{ideal} if it satisfies the following properties:

\begin{enumerate}
    \item \textbf{Additive subgroup:} \( I \) is an additive subgroup of \( \R \); that is:
    \begin{align*}
        &0 \in I, \\
        &\text{if } a, b \in I, \text{ then } a + b \in I.
    \end{align*}
    \item \textbf{Absorption property:} For all \( r \in R \) and \( a \in I \),
    \[
        ra \in I, \quad ar \in I.
    \]
    An ideal is called \textbf{proper} if it is a proper subset of $R$, i.e. $I \subsetneq R$.
\end{enumerate}
\end{definition}
\begin{remark}
Since $R$ is unital, the absorption property can be written concisely as $RI = IR = I$.
\end{remark}

\begin{example}
 An example of an ideal in Laurent polynomial ring $\R=\Laurent$ is
\[
(1+x,\,1+y) = \{ f(x,y)(1+x) + g(x,y)(1+y) \mid f,g \in \R \},
\]
that is, the set of all \(\R\)-linear combinations of \(1+x\) and \(1+y\).
\end{example}

We will often consider a special type of ideals called prime ideals.
\begin{definition}[Prime ideal]
A proper ideal \(P\subsetneq R\) is called
\textbf{prime} if, whenever \(a,b\in R\) satisfy
$ab\in P,$ then either
$a\in P$ or $b\in P.$
\end{definition}

Prime ideals are named as such because they generalize the divisibility behaviour of prime numbers to arbitrary rings, as illustrated by the following example.
\begin{example}
    The prime ideals of the integer ring $R = \mathbb{Z}$ are exactly $(p)$ for $p$ prime or $p=0$.
\end{example}
To see this, note that every ideal of $\mathbb Z$ has the form $(n) = n\mathbb Z=\{\dots,-n,0,n,2n,\dots\}$ for some $n\in \mathbb Z$, that is $(n)$ is set of all multiples of $n$. This means $a\in (n)$ iff $n$ divides $a$. Now, if $n$ is prime number, then $ab\in (n)$ means $n$ divides $ab$, which by Euclid's lemma means that $n$ divides either $a$ or $b$, so ideal $(n)$ is prime. If $n=0$, the same conclusion holds since $\mathbb{Z}$ has no zero divisors. Interestingly, if $n=1$, then $(n) = \mathbb{Z}$ is not a proper ideal, so it is not prime.  If $n$ is not prime, however, then it can be written as $n = pq$ where $n$ divides neither $p$ nor $q$, and so $(n)$ is not prime.

\noindent
Now let us look at some examples in the Laurent ring in one variable $\R=\mathbb{F}_2[x^{\pm 1}]$.
\begin{example}
The ideal $(1+x)$ is a prime ideal.
\end{example}
\begin{example}
The ideal
$I=(1+x^2)$ is not prime. Indeed,
$
(1+x)(1+x)=(1+x)^2= 1+x^2\in (1+x^2)$
but $1+x\notin (1+x^2)$.
Hence there exist \(a,b\in R\) such that \(ab\in I\) while
\(a,b\notin I\).
\end{example}

Given an ideal $I$, we can define the notion of a quotient ring in which, intuitively speaking, the elements of $I$ are identified with zero.
\begin{definition}[Quotient ring]
Let \(I\subseteq \R\) be an ideal, where $\R$ is a unital commutative ring. The \textbf{quotient ring} \(\R/I\) consists of the equivalence classes
\[
[f]=f+I,
\]
where \(f,g\in\R\) belong to the same equivalence class if
\[
f-g\in I.
\]
Addition and multiplication in \(\R/I\) are defined by
\[
[f]+[g]=[f+g],
\qquad
[f][g]=[fg].
\]
\end{definition}
\begin{remark}
Note that the quotient $\R/I$ as defined above is a ring if and only if $I$ is an ideal of $\R$. In that sense, ideals are to rings what normal subgroups are to groups. This is because multiplication of cosets, $(a+I)(b+I)=ab+I$, must not depend on the choice of representatives: if $a'=a+i$ for some $i\in I$, then $a'b=ab+ib$, which agrees with $ab$ modulo $I$ only if $ib\in I$ for every $i\in I$ and $b\in R$ -- precisely the absorption property that defines an ideal.
\end{remark}

\begin{example}
Let $\R=\Laurent$. A particularly important example is obtained by passing from an infinite lattice to a finite lattice. Consider the ideal
\[
I=(x^L-1,\,y^L-1)\subseteq\R.
\]
The corresponding quotient ring \(\R/I\) enforces the relations
\[
x^L=1,
\qquad
y^L=1,
\]
so that monomials are identified up to periodicity of period \(L\) in both directions. Thus, \(\R/I\) provides an algebraic description of a finite \(L\times L\) lattice. 
\end{example}

We now turn to the Krull dimension of a ring $S$. We will typically be interested in the case $S=R/I$, for an ideal $I$ of a unital commutative ring $R$.

Before giving the formal definition, it is worth building some intuition for what Krull dimension measures, particularly in the Laurent polynomial rings we use throughout this paper. Concretely, let $R = \mathbb{F}[x_1^{\pm1},\dots,x_N^{\pm1}]$ for a field $\mathbb{F}$. Informally, the Krull dimension of a ring $R$, $\dim R$, counts the number of variables that vary freely and independently across $R$. For $R$ itself, $x_1,\dots,x_N$ are $N$ independent variables, so $\dim R = N$.

Passing to a quotient $S=R/I$ then measures how many of these variables remain independent once the relations in $I$ have been imposed. This intuition can be made precise: if $\dim(R/I)=d$, then one can find $d$ \emph{algebraically independent units} $u_1,\dots,u_d \in R/I$, that is, invertible elements for which no nonzero polynomial $P$ satisfies $P(u_1,\dots,u_d)=0$ identically in $R/I$. Equivalently, the elements $u_1,\dots,u_d$ generate a subring of $R/I$ isomorphic to the Laurent polynomial ring $\mathbb{F}[x_1^{\pm1},\dots,x_d^{\pm1}]$, via the injective ring homomorphism
\[
\mathbb{F}[x_1^{\pm1},\dots,x_d^{\pm1}] \hookrightarrow R/I, \qquad x_i \mapsto u_i.
\]
In this sense, $\dim(R/I)$ is exactly the number of independent variables remaining in $R/I$ after quotienting by $I$; this perspective underlies the connection between Krull dimension and ground-state degeneracy \cite{haah_thesis}.

\begin{definition}[Krull dimension]
Let $S$ be a unital commutative ring. The \emph{Krull dimension} of $S$, denoted $\dim S$, is defined as the supremum of all integers $n \ge 0$ such that there exists a strictly increasing chain of prime ideals
\[
\mathfrak{p}_0\subsetneq\mathfrak{p}_1\subsetneq\dots\subsetneq\mathfrak{p}_n\subsetneq S
\]
in $S$. By convention, the zero ring has $\dim S=-1$.
\end{definition}

Having defined the Krull dimension of a ring, we now introduce a closely related notion, the height of an ideal, which is useful in computing the Krull dimension of quotients.
\begin{definition}[Height of an ideal]
Let $R$ be a commutative, unital ring. The \textbf{height} of a prime ideal $\mathfrak p\subsetneq R$, denoted $\operatorname{ht}(\mathfrak p)$, is the supremum of all integers $n\geq 0$ for which there exists a strictly increasing chain of prime ideals
\[
\mathfrak{p}_0 \subsetneq \mathfrak{p}_1 \subsetneq \cdots \subsetneq \mathfrak{p}_n = \mathfrak p
\]
in $R$. The height of a proper ideal $I\subsetneq R$ is the smallest height of a prime ideal containing it,
\[
\operatorname{ht}(I)=\min\{\operatorname{ht}(\mathfrak p)\,:\,\mathfrak p\supseteq I \text{ prime}\}.
\]
\end{definition}

\noindent
Height and Krull dimension are two sides of the same coin: $\operatorname{ht}(I)$ counts how many independent variables are used up by the relations generating $I$, while $\dim(R/I)$ counts how many variables remain independent afterwards. The following proposition makes this relationship precise.
\begin{proposition}[Corollary 13.4 in \cite{Eisenbud}]
Let $\R = \mathbb{F}[x_1^{\pm1},\dots,x_N^{\pm1}]$, where $\mathbb{F}$ is a field. Then for any ideal $I \subseteq R$,
\[
\dim R/I + \operatorname{ht}(I) = \dim R.
\]
\end{proposition}

\noindent
Let us look at a couple of examples.

\begin{example}
Let $S=\Laurent$. The chain
\[
(0) \subsetneq (x+1) \subsetneq (x+1,y+1)
\]
has length $2$, so $\dim S\geq 2$. One can show that there is no ideal $I$ with $(x+1,y+1)\subsetneq I \subsetneq S$, so this chain cannot be extended, and $\dim S = 2$ \cite{haah_thesis}.
\end{example}

\begin{example}
Let us look at an example where $I=(x+1+y)$, and $S=\R/ I$, where $R=\mathbb{F}_2[x_1^{\pm1},\dots,x_N^{\pm1}]$. Then, we can construct a sequence $(0)\subsetneq  (x+1+y) $, so $\operatorname{ht}(I)=1$ meaning that $\dim S=\dim R-1=N-1$. In fact, for any nonzero, non-unit $f \in R$, a similar argument (Krull's principal ideal theorem, Theorem 10.1 in \cite{Eisenbud}) shows $\operatorname{ht}((f))=1$, and hence $\dim R/(f) = \dim R - 1$.
\end{example}

\begin{example}
Take $I=(x+1,y+1)$, and $S=\R/ I$ with $\R=\Laurent$. Then, $(0)\subsetneq (x+1)\subsetneq (x+1,y+1)$, so $\operatorname{ht}(I)=2$ meaning that $\dim S=0$.   
\end{example}

\subsection{Determinantal ideals and rank over a ring}
\label{sec:det} 
We now consider an $m\times q$ matrix $A$ with entries in $\R$. Over a field, the rank of a matrix is the dimension of its column space. Over a general commutative, unital ring, rank is more subtle: the column space of $A$, that is $\im A$, is in general an $R$-module, and as such it does not have a well-defined dimension. Instead, we use an equivalent characterization of rank over a field in terms of minors, which naturally extends to matrices over arbitrary commutative, unital rings.
Take some matrix $M$ over a field. An $r\times r$ minor of $M$ is the determinant of an $r\times r$ submatrix, obtained by deleting all but $r$ rows and $r$ columns. Then $\operatorname{rank}(M)=k$ if and only if some $k\times k$ minor is nonzero while every $(k+1)\times(k+1)$ minor vanishes. As we shall see, this characterization extends to define rank for matrices over arbitrary commutative, unital rings.

\begin{definition}[Determinantal Ideal]
Let \(R\) be a commutative unital ring, and let \(A\) be an \(m\times q\) matrix with entries in \(R\). For an integer \(r\ge 1\), the \(r\)-th determinantal ideal \(I_r(A)\) is the ideal of \(R\) generated by all \(r\times r\) minors of \(A\).
Equivalently,
\[
    I_r(A)=\big(\det(A_{I,J}) \mid I\subseteq\{1,\dots,m\},\ J\subseteq\{1,\dots,q\},\ |I|=|J|=r\big),
\]
where \(A_{I,J}\) denotes the corresponding \(r\times r\) submatrix. 
\end{definition}

\begin{example}\label{ex:determinantal}
As an example, consider
\[
A=\begin{pmatrix}
x & y\\
y & x+y
\end{pmatrix}.
\]
over $\R=\Laurent$.
Then the \(1\times1\) determinantal ideal is
\[
I_1(A)=(x,y,y,x+y) \simeq (x, y) =\R,
\]
since \(x\) and \(y\) are units in \(\R\). The \(2\times2\) determinantal ideal is
\[
I_2(A)=(\det A)=(x^2+xy+y^2)\subseteq \R.
\]
\end{example}

\begin{remark}\label{rem:determinantal-chain}
The determinantal ideals of a matrix $A$ always form a decreasing chain of inclusions
\[
R = I_0(A) \supseteq I_1(A) \supseteq I_2(A) \supseteq \cdots,
\]
since every $r\times r$ minor can be expanded (via cofactor expansion along a row or column) as an $R$-linear combination of $(r-1)\times(r-1)$ minors, so $I_r(A) \subseteq I_{r-1}(A)$ for all $r\geq 1$.
\end{remark}

\begin{remark}
The chain in Remark~\ref{rem:determinantal-chain} gives a clean invertibility criterion. An $n\times n$ matrix $A$ over unital commutative ring $\R$ is invertible if and only if $I_n(A) = R$. Equivalently, $A$ is invertible if and only if its determinant is a unit of $\R$, since $I_n(A)=(\det(A))$, and $(\det(A))=R$ precisely when $\det(A)$ is a unit. Concretely, this means there exists an $n\times n$ matrix $S$ over $\R$ such that $SA=\mathbf{1}_n=AS$, where $\mathbf{1}_n$ is the $n\times n$ identity matrix. In this case, the map $A: R^n \to R^n$ is a bijection, since $I_n(A)=R$ forces $\im(A)=R^n$. In particular, if $\R=\Laurent$, this means $A$ is invertible if and only if $\det A = x^ay^b$ for some $a,b$.
\end{remark}

\begin{definition}[Rank of a matrix over a ring \cite{haah_thesis}]
Let $R$ be a commutative, unital ring and let $A$ be an $m\times q$ matrix with entries in $R$. The \textbf{rank} of $A$, denoted $\operatorname{rank}(A)$, is the largest integer $k$ such that the $k$-th determinantal ideal $I_k(A)$ is nonzero.
\end{definition}

\begin{example}
The matrix $A$ from Example~\ref{ex:determinantal} has rank $2$: we computed $I_2(A)=(x^2+xy+y^2)\neq 0$, and since $A$ is $2\times 2$, no larger determinantal ideal exists, so $\operatorname{rank}(A)=2$.
\end{example}

\begin{example}
Consider
\[
B=\begin{pmatrix}
x & y\\
x & y
\end{pmatrix}.
\]
over $\R=\Laurent$. Since the two rows are identical, $\det(B)=xy-xy=0$, so $I_2(B)=0$. However, $I_1(B)=(x,y)=R\neq 0$, since $x,y$ are units in $R$. Hence $\operatorname{rank}(B)=1$.
\end{example}

In our models, we most commonly compute the Krull dimension of $R/I_q(H)$, where $I_q(H)$ is the determinantal ideal of the $m\times q$ excitation map $H$, and we use $R=\Laurent$. Concretely, $I_q(H)$ vanishes exactly where $H$ fails to have full rank $q$, that is, where a nontrivial finite-support solution to $Hx=0$ exists; such solutions are precisely the local symmetries. By the independent-variable picture developed above, $\dim(R/I_q(H))=d$ then means there are $d$ algebraically independent directions along which this rank deficiency persists, and each such direction contributes an extensive family of degenerate ground states as the system size grows. This is what underlies the precise statement: there exists an infinite family of system sizes $L$ such that the number of ground states on an $L\times L$ torus scales as $2^{cL^{d}}$ for some constant $c>0$, so that $\dim(R/I_q(H))$ directly controls the scaling exponent of the ground-state degeneracy. This statement is a generalization of Haah's result \cite{haah_thesis} for quantum stabilizer codes to classical systems.

\section{Thickened boundary and locality of column operations}

\label{app:peirels_details}
In this appendix, we introduce the notion of a thickened boundary needed for Peierls' condition. To formulate Peierls' condition, we need to identify the boundaries separating regions corresponding to different periodic ground states. To do so, we first need to determine when a configuration locally agrees with a given periodic ground state. This allows us to identify the sites where such local agreement fails and hence to define the boundary of a configuration. We then introduce the thickened boundary, which accounts for a finite neighbourhood around these boundary sites.

We use the sup norm on \(\mathbb Z^2\),
\[
\|j\|_\infty := \max_{1\le k\le d}|j_k|,
\]
and define
\[
B(r):=\{j\in\mathbb Z^2:\|j\|_\infty\le r\}.
\]
Thus, \(i+B(r)\) is the d-dimensional cube of side length \(2r+1\) centered at \(i\). Let
\[
g^{\mathrm{per}}(\Phi)=\{\eta^1,\dots,\eta^m\}
\]
be the set of periodic ground states of \(\Phi\), and let
\[
r^\ast
:=
\operatorname{lcm}\{l_k^\# : 1\le k\le d,\ 1\le \#\le m\},
\]
with \(r^\ast\ge r(\Phi)\), where
\((l_1^\#,\dots,l_d^\#)\) denotes the period of \(\eta^\#\).

\begin{definition}
A site \(i\in\mathbb Z^2\) is called \(\#\)-correct in a configuration
\(\omega\in\Omega\) if
\[
\omega_j=\eta^\#_j
\qquad
\forall j\in i+B(r^\ast).
\]
\end{definition}
Equivalently, \(\omega\) agrees with the ground state \(\eta^\#\) on the entire cube of length \(2r^\ast+1\) centered at \(i\).

\begin{definition}
The boundary of a configuration \(\omega\) is
\[
\mathcal B(\omega)
:=
\{i\in\mathbb Z^2 :
\text{$i$ is not \(\#\)-correct for any ground state}\}.
\]
\end{definition}
Thus \(\mathcal B(\omega)\) is the set of sites near interfaces or defects, where \(\omega\) does not locally resemble any pure phase. Simply put, take some point in $\omega$, look at the cube of size $r_*$ surrounding it. Check if the cube agrees with any of the periodic ground states; if it does not append this point to the boundary $\mathcal{B}(\omega)$.

\begin{definition}
\label{def:thick_boundary}
The thickened boundary of \(\omega\) is
\[
\Gamma(\omega)
:=
\bigcup_{i\in\mathcal B(\omega)}
\big(i+B(r^\ast)\big).
\]
\end{definition}
Equivalently, \(\Gamma(\omega)\) is the \(r^\ast\)-neighbourhood of the boundary. In simple words, \(\Gamma(\omega)\) is the set of all points within distance \(r_*\) of the boundary \(\mathcal B(\omega)\).

\begin{lemma}
\label{lemma:row_agreement}
Adopt the setting of Proposition~\ref{prop:column_operations}: $H'=HE$,
with $E=E^{(1)}\dots E^{(k)}$ a finite product of $k$ elementary column operations, $R$ and
$\Lambda_\ell=B(\ell)$ as defined there, and $E_\ell$ the restriction of
$E$ to $\Lambda_\ell$ constructed there. Let $H_\ell,H'_\ell$ be obtained
from $H,H'$ by puncturing to $\Lambda_\ell$. Then $H_\ell E_\ell$ and
$H'_\ell$ can only disagree on checks in
$\partial_{2R}\Lambda_\ell=B(\ell)\setminus B(\ell-2R)$.
\end{lemma}

\begin{proof}
The proof has two parts. First, we bound how much the range of a check
can grow under a single elementary column operation; this will let us
control how far each step of the composition $E^{(1)},\dots,E^{(k)}$ can
push a check away from where it started. Then, we apply the same
bound step by step to the intermediate rows $H,HE^{(1)},\dots,HE^{(1)}\cdots
E^{(k)}=H'$, showing inductively that each stays far enough from
$\partial_R\Lambda_\ell$ for the corresponding restricted operation
$E_\ell^{(j)}$ to agree with $E^{(j)}$ there --- which lets us conclude
that  the $\mathbb F_2$-restriction of the whole composition to $\Lambda_\ell$ coincides with $H_\ell E_\ell$ away from $\partial_{2R}\Lambda_\ell$.

Let $E^{(i)}$ be the elementary operation adding $\tau_i\in\operatorname{Mon}(R)$ times column $p$ to column $q$; since the only nonzero off-diagonal entry of $E^{(i)}$ is $\tau_i$, $\operatorname{diam}(E^{(i)})$ is the distance from $\tau_i$'s exponent vector to the origin.
Let $A$ be a matrix over $R$ and $A':=AE^{(i)}$. Every column of $A'=AE^{(i)}$ is unchanged except column $q$, which
becomes $A'_{q}=A_{q}+\tau_iA_{p}$.
Hence row $c$ of $A'$ only differs from row $c$ of $A$ by adding a $\tau_i$-shifted copy of $A_{c,p}$ into
entry $q$, so, by the triangle inequality,
\[
\operatorname{diam}(\text{row }c\text{ of }A')\le\operatorname{diam}(\text{row }c\text{ of }A)+\operatorname{diam}(E^{(i)}).
\]

We now fix $c\in B(\ell-2R)$ and show that row $c$ of $H_\ell E_\ell$
agrees with row $c$ of $H'_\ell$.

Let $v_0:=$ row $c$ of $H$, and
$v_j:=v_{j-1}E^{(j)}$ for $j=1,\dots,k$, so
that $v_k=$ row $c$ of $H'=HE$. Applying the diameter bound established
above repeatedly,
\begin{equation}
\operatorname{diam}(v_j)\le\operatorname{diam}(v_0)+\sum_{i=1}^j\operatorname{diam}(E^{(i)})
\le \operatorname{diam}(H)+\sum_{i=1}^j\operatorname{diam}(E^{(i)})
\le (j+1)\frac{R}{k}
\label{eq:reach_vj}
\end{equation}
for $j=0,\dots,k$.

Similarly, we define $v_\ell^j$ to be the $\mathbb F_2$-restriction of
$v_j$ to $\Lambda_\ell$. We show, by induction on $j=0,\dots,k$, that
$u_j:=u_{j-1}E_\ell^{(j)}$ (with $u_0:=$ row $c$ of $H_\ell$) equals
$v_\ell^j$. For $j=0$, $u_0=v_\ell^0$ by definition.

Assume $u_{j-1}=v_\ell^{j-1}$. By \eqref{eq:reach_vj},
$\operatorname{diam}(v_{j-1})\le jR/k$, so the support of $v_{j-1}$ lies
within $B(\ell-2R+jR/k)$. Every point in this support is therefore at
distance at least
\[
\ell-\Bigl(\ell-2R+j\frac{R}{k}\Bigr)=2R-j\frac{R}{k}\ \ge\ R
\]
from $\partial\Lambda_\ell$, using $j\le k$. Since $E_\ell^{(j)}$ agrees
with $E^{(j)}$ at every site at distance at least $R$ from
the boundary, this gives
\[
u_j=u_{j-1}E_\ell^{(j)}=v_\ell^{j-1}E_\ell^{(j)}=\bigl(v_{j-1}E^{(j)}\bigr)_\ell=v_\ell^j.
\]
This completes the induction.

Hence row $c$ of $H_\ell E_\ell$ equals $u_k=v_\ell^k$, which is row $c$ of $H'_\ell$. Since this holds for every $c\in B(\ell-2R)$, the two matrices can only disagree on checks in $\partial_{2R}\Lambda_\ell$, as claimed.
\end{proof}

We now give the proof of Proposition~\ref{prop:column_operations}, which we restate here for convenience.

\begin{restated}{Proposition}{prop:column_operations}
Column operations do not change the infinite-system free energy density (Definition~\ref{def:free_energy_density}).
\end{restated}

\begin{proof}
Suppose that $H'$ is obtained from $H$ by a finite sequence of column
operations, and let $E$ be the matrix describing these column operations. Thus, on the infinite system,
\[H'=HE.\]

We outline the strategy before giving the details. We will constrain the
system to a finite box $\Lambda_\ell$ of side length $\ell$ by puncturing,
obtaining explicit $\mathbb F_2$ matrices $H_\ell$, $H'_\ell$, and an invertible matrix
$E_\ell$ built from $E$ in a compatible way. Since $E_\ell$ is invertible,
it defines a bijective change of variables under which $H_\ell$ and
$H_\ell E_\ell$ have exactly the same free energy. We will then use a
range $R$, independent of $\ell$, and show that $H'_\ell$ and
$H_\ell E_\ell$ can only disagree on checks lying within distance $R$ of
the boundary of $\Lambda_\ell$, a region whose size grows linearly in
$\ell$ rather than quadratically. This lets us bound the energy
discrepancy between $H'_\ell$ and $H_\ell E_\ell$ on any fixed
configuration by $\order{\ell}$. Since $|\Lambda_\ell| = \order{\ell^2}$,
this difference vanishes in the free energy density as $\ell\to\infty$,
giving $f(H',\beta)=f(H,\beta)$.

Let $\Lambda_\ell=B(\ell)$ be the square of side length $2\ell+1$. Writing
$E=E^{(1)}E^{(2)}\cdots E^{(k)}$ as a product of $k$ elementary column
operations, we set
\[
R:=k\cdot\max\bigl(\operatorname{diam}(H),\operatorname{diam}(H'),\operatorname{diam}(E^{(1)}),\dots,\operatorname{diam}(E^{(k)})\bigr),
\]
where $\operatorname{diam}(A)$ for a matrix/polynomial $A$ means the
diameter of the union of supports of its entries --- the same notion
Section~\ref{sec:setup} uses for potentials. Recall that, by convention, the origin is included in the support. Using this $R$, we define the thickened
boundary (see Definition~\ref{def:thick_boundary}) of $\Lambda_\ell$ by
\[
\partial_R\Lambda_\ell:=B(\ell)\setminus B(\ell-R),
\]
the set of sites within distance $R$ of the perimeter of $\Lambda_\ell$.
Since $R$ does not depend on $\ell$, $|\partial_R\Lambda_\ell|=\order{\ell}$.

We now restrict the system to the finite square $\Lambda_\ell$. Define
\[
H_\ell:=H_{\mathbb F_2,\Lambda_\ell},
\qquad
H'_\ell:=H'_{\mathbb F_2,\Lambda_\ell},
\]
the finite-dimensional matrices over $\mathbb F_2$ obtained from $H$ and
$H'$ by puncturing, that is, by deleting all rows and columns
corresponding to sites outside $\Lambda_\ell$. In particular, $H_\ell$ and
$H'_\ell$ are indexed by the same set of checks (rows) and the same set
of bits (columns), namely those with support in $\Lambda_\ell$.

Similarly, we can restrict our column operations $E=E^{(1)}\dots E^{(k)}$ on $\Lambda_\ell$. Since $E^{(1)}$ is a translation-invariant elementary
column operation, it consists of an identical elementary column operation
applied at every lattice site. We define $E_\ell^{(1)}$ to be the matrix over $\mathbb F_2$ that performs this column operation at every bulk
site --- those at distance greater than $R$ from the boundary of
$\Lambda_\ell$ --- and acts as the identity at every site in
$\partial_R\Lambda_\ell$, which we call the truncation region. \footnote{We could have chosen the truncation region to be tighter, for
example $R/k$, but since we are interested in asymptotics, prefactors of
order $\order{1}$ are irrelevant to us.} 
Note that $E_\ell^{(1)}$ is therefore position-dependent within $\Lambda_\ell$: it acts as the identity in the truncation region $\partial_R\Lambda_\ell$, but as the genuine column operation in the bulk, unlike $E^{(1)}$, which acts identically at every site of the infinite lattice.
By this definition, $E_\ell^{(1)}$ is a
product of elementary column operations on $\mathbb F_2$, and is
therefore invertible. We define $E_\ell^{(i)}$ analogously for each $i$,
and set $E_\ell:=E_\ell^{(1)}E_\ell^{(2)}\cdots E_\ell^{(k)}$, which is
again invertible.

By construction, $H'_\ell$ and $H_\ell E_\ell$ act identically outside
$\partial_{2R}\Lambda_\ell$, and can therefore only disagree on rows
(checks) in $\partial_{2R}\Lambda_\ell$. 
The idea is fairly simple: applying each operation $E_\ell^{(i)}$ can push
a check's support toward the boundary by at most $R/k$, so composing all $k$
operations can push it out by at most $R$ in total--- see Lemma~\ref{lemma:row_agreement} for details. 
Note that we use $\partial_{2R}\Lambda_\ell$ here, not $\partial_R\Lambda_\ell$: the region of potential disagreement is twice as wide as the region where checks are truncated, since a check can drift by up to $R$ during the composition before it need ever enter $\partial_R\Lambda_\ell$.

From here, the argument proceeds in two steps. First, since $E_\ell$ is
invertible, it defines a bijective change of variables under which
$H_\ell$ and $H_\ell E_\ell$ have exactly the same free energy. Second, we
show that $H'_\ell$ and $H_\ell E_\ell$ have the same free energy density
up to a correction of size $\order{R/\ell}$, using that they can only
disagree on rows in $\partial_{2R}\Lambda_\ell$.

For a configuration $x$, the vector $H_\ell x$ records the violated checks,
and hence $|H_\ell x|$ is the energy of $x$. The corresponding
finite-volume partition function is
\[
Z_{\Lambda_\ell}(H_\ell,\beta)
=
\sum_{x\in\mathbb F_2^{n_{\Lambda_\ell}}}
\exp\left(-\beta|H_\ell x|\right),
\]
where $n_{\Lambda_\ell}$ denotes the number of spin variables in
$\Lambda_\ell$; since there are $q$ spin variables per unit cell,
$n_{\Lambda_\ell}=q|\Lambda_\ell|$. The partition function
$Z_{\Lambda_\ell}(H'_\ell,\beta)$ is defined analogously with $H_\ell$ replaced by
$H'_\ell$.

Since $E_\ell$ is invertible over $\mathbb F_2$, the map $y=E_\ell x$ is a
bijection on $\mathbb F_2^{n_{\Lambda_\ell}}$. For every $x$,
$H_\ell E_\ell x = H_\ell y$, so
\[
Z_{\Lambda_\ell}(H_\ell E_\ell,\beta)
=\sum_x \exp(-\beta|H_\ell E_\ell x|)
=\sum_y \exp(-\beta|H_\ell y|)
=Z_{\Lambda_\ell}(H_\ell,\beta),
\]
where the middle equality relabels the sum via the bijection $y=E_\ell x$.

It remains to compare $H_\ell E_\ell$ and $H'_\ell$. Write
\[
D_\ell:=H'_\ell-H_\ell E_\ell,
\]
which is well-defined since $H_\ell$ and $H'_\ell$ share the same row and
column index sets. There exists $C>0$, independent of $\ell$, such that
$D_\ell$ has at most $C\ell$ non-zero rows, corresponding to the checks
in $\partial_R\Lambda_\ell$. Consequently, for every configuration
$x$,
\[
|D_\ell x|\leq C\ell.
\]
Since $H'_\ell x = H_\ell E_\ell x + D_\ell x$, the triangle inequality
$\bigl||u+v|-|u|\bigr|\leq |v|$ for vectors $u,v$ over $\mathbb F_2$ gives
\[
\bigl| |H'_\ell x|-|H_\ell E_\ell x|\bigr|\leq |D_\ell x|\leq C\ell
\]
for every configuration $x$. Multiplying by $-\beta$ and exponentiating,
\[
e^{-\beta C\ell}e^{-\beta|H_\ell E_\ell x|}
\leq e^{-\beta|H'_\ell x|}
\leq e^{\beta C\ell}e^{-\beta|H_\ell E_\ell x|}.
\]
Summing over all configurations $x$ gives
\[
e^{-\beta C\ell}Z_{\Lambda_\ell}(H_\ell E_\ell,\beta)
\leq Z_{\Lambda_\ell}(H'_\ell,\beta)
\leq e^{\beta C\ell}Z_{\Lambda_\ell}(H_\ell E_\ell,\beta).
\]

Combining this with $Z_{\Lambda_\ell}(H_\ell E_\ell,\beta)=Z_{\Lambda_\ell}(H_\ell,\beta)$ shown above
\[
e^{-\beta C\ell}Z_{\Lambda_\ell}(H_\ell,\beta)
\leq Z_{\Lambda_\ell}(H'_\ell,\beta)
\leq e^{\beta C\ell}Z_{\Lambda_\ell}(H_\ell,\beta).
\]
Taking logarithms and dividing by $\beta|\Lambda_\ell|$ gives
\[
\left|
-\frac{1}{\beta|\Lambda_\ell|}
\log Z_{\Lambda_\ell}(H'_\ell,\beta)
+
\frac{1}{\beta|\Lambda_\ell|}
\log Z_{\Lambda_\ell}(H_\ell,\beta)
\right|
\leq
\frac{C\ell}{|\Lambda_\ell|}.
\]
Since the right-hand side vanishes in the limit $\ell\to\infty$, by the
definition of the free-energy density,
\[
f(H',\beta)=f(H,\beta).
\]
\end{proof}

\section{Fractal generator}
\label{app:fractal_gen}
In this section, we provide the proofs about properties of fractal generators and implications of their existence, which were omitted from Section~\ref{sec:fractal_gen} of the main text.

\begin{restated}[Fractal generators yield low-lying self-similar excitations \cite{haah_thesis}]{Proposition}{prop:fractal_excitations}
Let \(H\) be the excitation map of the system, and suppose the system admits a fractal generator \(f\).
Then, there exists an infinite sequence of excitations \(\{E_r\}_{r\ge 0}\) such that:

\begin{enumerate}

    \item The energy of \(E_r\) is \(\order{1}\), independent of \(r\).

    \item The distance $d_r$ between the two furthest violated constraints in $E_r$ grows exponentially with $r$. Here, distance is defined in the usual Euclidean sense, $d=\sqrt{x^2+y^2}$, where $x$ and $y$ denote the horizontal and vertical separations between the violated constraints, respectively.

    \item Each \(E_r\) is self-similar in the sense that \(E_r\) can be written as a linear combination of \(\Order{1}\) translated copies of \(E_{r-1}\).
  
    \item The energy barrier \(\Delta(E_r)\) to construct (or destroy) excitation $E_{r}$ is upper bounded by
\[
\Delta(E_r) = \order{r} = \order{\log d_r}.
\]

\end{enumerate}
\end{restated}

\begin{proof}

Let \(f\) be a fractal generator, so there exists \(p\in R^{q}\) and
\(e\in R^{m}\setminus \im(H)\) such that
\[
Hp=fe.
\]
For each \(r\ge 0\), define
\[
E_{r,e}:=f^{2^r-1}p.
\]
Then
\[
HE_{r,e}
=
Hf^{2^r-1}p
=
f^{2^r}e.
\]
Now, we prove statements 1-4.

\begin{enumerate}
    \item We first show that the energy of \(E_{r,e}\) is independent of \(r\).  Let $\mathcal E(p)$ denote the energy of the configuration $p$.
Since the coefficient ring has characteristic \(2\), the Freshman's Dream
identity implies
\[
(a+b)^{2^r}=a^{2^r}+b^{2^r}.
\]
Consequently, raising a polynomial to the \(2^r\)-th power merely rescales
the exponents of its monomials and does not change the number of nonzero
coefficients. Therefore \(f^{2^r}e\) contains exactly as many nonzero
coefficients as \(fe\). Since the energy is defined as the number of
nonzero coefficients in the syndrome, it follows that
\[
\mathcal E(E_{r,e})
=
\mathcal E(E_{0,e}),
\]
and hence \(\mathcal E(E_{r,e})=\Order{1}\).

\item We show that the size of \(E_{r,e}\) grows exponentially with \(r\).
The support of \(f^{2^r}e\) is obtained from the support of \(fe\) by
multiplying every exponent vector by \(2^r\). Thus the linear dimensions of
the syndrome grow proportionally to \(2^r\). Since
\[
HE_{r,e}=f^{2^r}e,
\]
the violated checks are separated by distances of order \(2^r\), and the
excitation therefore occupies a region whose characteristic length scale is
\(\Theta(2^r)\). 
Thus $d_r$ grows exponentially in $r$. 

\item The excitations have a recursive self-similar structure.
Indeed,
\[
E_{r+1,e}
=
f^{2^{r+1}-1}p
=
f^{2^r}\,E_{r,e}.
\]
Again using the Freshman's Dream identity, the polynomial \(f^{2^r}\) has
the same number of nonzero terms as \(f\). Writing
\[
f
=
\sum_{i=1}^{\ell} x^{\alpha_i} y^{\beta_i},
\]
where \(\ell\) is the number of nonzero terms of \(f\), and $\alpha_i,\beta_i$ specify the powers of polynomial in $f$. By noting that $
f^{2^r}
=
\sum_{i=1}^{\ell}
x^{2^r\alpha_i}y^{2^r\beta_i},
$, we obtain
\[
E_{r+1,e}
=
\sum_{i=1}^{\ell}
x^{2^r\alpha_i}y^{2^r\beta_i}E_{r,e}.
\]
Thus \(E_{r+1,e}\) is a linear combination of \(\ell=\Order{1}\) translated
copies of \(E_{r,e}\). Since \(\ell\) is independent of \(r\), the family
\(\{E_{r,e}\}_{r\ge0}\) is self-similar.
\item Let $\Delta(E_{r,e})$
  denote the energy barrier for creating $E_{r,e}$
  from the vacuum. To create $E_{r+1,e}$, one may create $\ell$ translated copies of $E_{r,e}$
  one at a time. 
  Creating each copy costs at most $\Delta(E_{r,e})$, and adding an additional translated copy changes the energy by at most a constant $C=\mathcal{E}(E_{r,e})=\mathcal{E}(E_{0,e})$, independent of $r$, because each copy has constant final energy. Hence the maximum energy encountered in the construction of $E_{r+1,e}$ is bounded by
\[\Delta(E_{r+1,e})\leq \Delta(E_{r,e})+\ell C.\]
Iterating the recurrence yields
\[\Delta(E_{r,e})\leq \Delta(E_{0,e})+r\ell C,\]
and so 
\[\Delta(E_{r+1,e})=\order{r}=\order{\log d_r}.\]
\end{enumerate}

\end{proof}

\section{Redundancies and Kramers--Wannier dualities over polynomial rings}\label{app:dual}

In this appendix, we establish the conditions under which a Kramers--Wannier dual of a model specified by \(H\) can be constructed in the polynomial-ring formalism. Under the assumptions that \(\ker H=0\) and that \(H\) admits no fractal generator, we show that the module of local redundancies is given by
$\mathcal R_H=\ker H^\dagger.
$
We then construct a matrix \(G\) whose columns generate \(\ker H^\dagger\) and show that the sequence
$
R^q \xrightarrow{\,H\,} R^m \xrightarrow{\,G^\dagger\,} R^{m-q}
$
is dual-exact. This establishes that \(G\) defines a Kramers--Wannier dual of \(H\) in the thermodynamic limit. We further derive the corresponding Kramers--Wannier duality relation for the free energy.

In contrast to Kramers--Wannier duality for finite \(\mathbb F_2\) matrices, such a local dual need not exist over the polynomial ring. In particular, the construction requires  \(\coker H\) to be torsion-free, or equivalently, that the redundancies are local. Thus, while Kramers--Wannier duality can always be performed, the resulting dual model is local only in the absence of fractal generators.

We begin by showing that an \(m\times q\) matrix \(H\) with no fractal generator and satisfying \(\ker H=0\) must obey \(q<m\). This allows us to construct a matrix \(G\) and the corresponding dual-exact sequence.

\begin{lemma}
\label{lem:injective_implies_q_le_m}
Let \(H:R^q\to R^m\), where \(R=\mathbb F_2[x^{\pm1},y^{\pm1}]\), and suppose
that \(\ker H=0\). Then \(q\le m\).
\end{lemma}

\begin{proof}
Let \(K=\mathrm{Frac}(R)\) be the field of fractions of \(\R\). 
By tensoring the exact sequence
\[
0 \longrightarrow \ker H \longrightarrow R^q \xrightarrow{\,H\,} R^m
\]
with \(K\), we preserve exactness:
\[
0 \longrightarrow K\otimes_R \ker H
\longrightarrow K\otimes_R R^q
\xrightarrow{\,1\otimes H\,}
K\otimes_R R^m.
\]
Using the natural identifications
\[
K\otimes_R R^q \cong K^q
\qquad\text{and}\qquad
K\otimes_R R^m \cong K^m,
\]
the map \(1\otimes H\) is exactly the extension of scalars
\[
H_K:K^q\to K^m.
\]
Therefore,
\[
\ker H_K \cong K\otimes_R \ker H.
\]
In particular, if \(\ker H=0\), then $\ker H_K=0.$ Now, \(H_K\) is a linear map between finite-dimensional \(K\)-vector spaces. By
the rank--nullity theorem,
\[
q
=
\dim_K(K^q)
=
\dim_K(\ker H_K)
+
\dim_K(\im H_K).
\]
Since \(\ker H_K=0\), it follows that
\[
q=\dim_K(\im H_K).
\]
On the other hand, \(\im H_K\) is a subspace of \(K^m\), and therefore
$
\dim_K(\im H_K)\leq \dim_K(K^m)=m.
$
Hence $q\leq m.$
\end{proof}

\begin{lemma}
\label{lem:square_case_gives_torsion}Suppose that
\(\ker H=0\), \(\coker H\neq 0\), and \(q=m\). Then \(\coker H\) has a nonzero
torsion element.
\end{lemma}

\begin{proof}
Since \(q=m\), the matrix \(H\) is square. We first show that \(\det H\neq 0\).
Suppose, for contradiction, that \(\det H=0\). Then, after extending scalars to
the fraction field \(K=\mathrm{Frac}(R)\), the matrix \(H_K\) is singular.
Hence
\[
\ker H_K\neq 0 \implies \ker H\neq 0,
\]
contradicting the
assumption \(\ker H=0\). Therefore $\det H\neq 0.$

Since \(\coker H\neq0\), at least one standard basis vector \(e_j\in\R^q\) is not in \(\im H\). Let
\[
  p = \operatorname{adj}(H)e_j .
\]
where \(\operatorname{adj}(H)\) is the adjugate matrix, i.e. \(\operatorname{adj}(H)_{ij} = C_{ji}\) for \(C_{ji}\) the \((j, i)\) cofactor of \(H\).
Then, since $H$ is square (\(q = m\)) by the cofactor expansion
\[
  H p
  =
  H\operatorname{adj}(H)e_j
  =
  (\det H)e_j .
\]
Since \(e_j\notin\im H\), this shows that \(\det H\) is a fractal generator, contradicting the assumption that \(H\) admits no fractal generator. 

We note that this implies that $\det H$ is not a monomial, since $\det H \in \text{Mon}(\R)\; \implies \forall i,e_i \in \im H \implies \coker H=0$. 
\end{proof}

\begin{proposition}
\label{prop:no_fractal_implies_m_greater_q}
Suppose that
\[
\ker H=0,\qquad \coker H\neq 0,
\]
and suppose that \(H\) admits no fractal generator. Then
\[
m>q.
\]
\end{proposition}

\begin{proof}
By Lemma~\ref{lem:injective_implies_q_le_m}, the assumption \(\ker H=0\)
implies
\[
q\le m.
\]
It remains to rule out the case \(q=m\).

Suppose, for contradiction, that \(q=m\). Then by
Lemma~\ref{lem:square_case_gives_torsion}, \(\coker H\) has a nonzero torsion
element. However, by Proposition~\ref{prop:coker_torsion_fractal}, the absence
of fractal generators is equivalent to \(\coker H\) being torsion-free. This is
a contradiction. Therefore, $q<m$.
\end{proof}

\begin{boxedprop}
 Let $\coker H \neq 0$, $\ker H = 0$, and $H$ not admit a fractal generator. Then, the local redundancy module $\RH = \ker H^\dagger$ is nontrivial, and, with $G$ a finite generating map for $\RH$, the following sequence is dual-exact
\[
    \R^{m-q} \xrightarrow{G} \R^m \xrightarrow{H^\dagger} \R^q.
\]   

\end{boxedprop}

\begin{proof}
We note that since $q<m$ by Proposition~\ref{prop:no_fractal_implies_m_greater_q}, then $ \RH=\ker H^\dagger\neq0$. By tensoring with $K=\rm{Frac}(\R)$,  and using rank-nullity argument, we obtain $\RH \cong R^{m-q}$.
Choose a finite generating map
\[
  G:\R^{m-q}\to \R^m
\]
for \(\RH\), i.e.
\[
  \im G=\RH=\ker H^\dagger .
\]
Then, the sequence
\[
  \R^{m-q} \xrightarrow{G} \R^m \xrightarrow{H^\dagger} \R^q
\]
is exact at \(\R^m\) by construction. What remains is to prove exactness of the dual sequence
\[
  \R^q \xrightarrow{H} \R^m \xrightarrow{G^\dagger} \R^{m-q}
\]
at \(\R^m\), namely
\[
  \ker G^\dagger=\im H .
\]
The inclusion \(\im H\subseteq \ker G^\dagger\) follows from \(H^\dagger G=0\). Thus it suffices to show the reverse inclusion. This is equivalent to showing that
\[
  \ker G^\dagger/\im H=0.
\]
But this quotient is naturally the torsion submodule of
\[
  \CH=\coker H.
\]
Since the absence of fractal generators is precisely the statement that \(\CH\) is torsion-free  (Proposition 3.5.1. \cite{haah_thesis}), the quotient vanishes, and hence
\[
  \ker G^\dagger=\im H.
\]

\end{proof}

\begin{boxedprop}
Let $\coker H \neq 0$, $\ker H = 0$, and $H$ not admit a fractal generator. Let  $G$ a finite generating map for $\RH=\ker H^\dagger$. Then, free energy density associated with excitation map $G$ is:
\[
f(G,\beta)=f(H,\beta^*)+\beta^{-1}(m-q)\log \mathcal{Z}_1(\beta^*)
\]
where $\beta^*$ is the Kramers--Wannier dual inverse temperature, defined by $e^{-\beta^*}=\tanh(\beta/2),$ and $\mathcal{Z}_1(\beta)=1+e^{-\beta}$.
\end{boxedprop}

\begin{proof}
Consider the model placed on \(B(L)\), a square of linear size \(L\). We place the matrix \(H\) on this finite system to obtain the finite-volume excitation map \(H_L\) over \(\mathbb F_2\). This is done by truncating the terms that extend across the boundary, while keeping the number of rows equal to \(mL^2\).
By finite-volume Kramers--Wannier duality \cite{Andrew_lucas}, 
\[
f(\widetilde{G}_L,\beta)=f(H_L,\beta^*)+\beta^{-1}(m-q)\log \mathcal{Z}_1(\beta^*)
\]
where \(\widetilde{G}_L\) is a generating matrix for \(\ker H_L^\dagger\). This should be distinguished from \(G_L\), which is obtained by placing the local matrix \(G\) on the finite square in the same manner as \(H_L\).

We have to show that $G_L$ and
$\widetilde{G}_L$ have the same free energy density in the
limit $L\to\infty$. By rank-nullity,
\[
\dim_{\mathbb F_2}\ker H_L^\dagger
=
(m-q)L^2+\dim_{\mathbb F_2}\ker H_L.
\]
Moreover, $\dim_{\mathbb F_2}\ker H_L=\mathcal O(L),$
since the only codewords that can appear in the finite system come from
the boundary. Now, $(m-q)L^2=\dim_{\F}\im G_L$, with $\im G_L \subseteq\ker H^{\dagger}_L $, meaning that
\[
\dim_{\F}\im \Tilde{G}_L-\dim_{\F}\im G_L=\order{L}.
\]
 Equivalently, $\widetilde{G}_L$ can be obtained from $G_L$ by adding only $\order{L}$ extra independent generators, so we can write:
\[
\widetilde{G}_{L}
=
\begin{pmatrix}
G_{L} & Y
\end{pmatrix},
\]
where $Y$ has $l=\mathcal O(L)$ columns.  Therefore,
\[
Z_{B(L)}(\widetilde G_L,\beta)
=
\sum_{\vec x}
e^{-\beta|\widetilde G_L \vec x|}
=
\sum_{\vec x,\vec y}
e^{-\beta|G_L\vec x+Y\vec y|}
.
\]
We obtain
\[
e^{-\beta l}Z_{B(L)}(G_L,\beta)
\le
Z_{B(L)}(\widetilde G_L,\beta)
\le
2^l Z_{B(L)}(G_L,\beta).
\]
Combining this with finite-volume Kramers--Wannier duality gives
\[
f(G,\beta)
=
f(H,\beta^*)
+
\beta^{-1}(m-q)\log \mathcal Z_1(\beta^*).
\]

\end{proof}

\section{Proof of the structure lemma}\label{sec:detailed_proof_algebraic_statement}

In this section, we establish the results needed to prove the main structure theorem, Theorem~\ref{theorem:main_thm}. The direct aim of this section is to show that models described by \(H\), with \(\ker H=0\) and \(\coker H\) torsion-free, are algebraically equivalent to \(k=\dim_{\mathbb F_2}\Tor\coker H^\dagger\) copies of the two-dimensional Ising model.

We begin by relating the Krull dimension of the determinantal ideal \(I_q(H)\) to the existence of fractal generators. From this point onward, we restrict to models with \(\ker H=0\) and torsion-free \(\coker H\). We first consider the special case \(k=0\), that is, when \(\coker H^\dagger\) is torsion-free. We show directly that in this case the model is algebraically equivalent to a paramagnet, corresponding to zero copies of the Ising model. 

For \(k>0\), we first show that, after a finite coarse-graining, the annihilator of \(\coker H^\dagger\) can be brought to the form \((1+x,1+y)\), using the relation between Krull dimension and fractal generators established at the beginning of this section.
Using this result, we show that one copy of the two-dimensional Ising model can be isolated algebraically,
\[
H\sim H_{\mathrm{Ising}}\oplus H_{\mathrm{rest}},
\]
with the torsion dimension associated with the remaining sector \(H_{\mathrm{rest}}\) reduced by one.
Iterating this procedure isolates \(k\) copies of the two-dimensional Ising model.
Once the remaining sector has vanishing torsion, the \(k=0\) result reduces it to a paramagnet, yielding the decomposition required for Theorem~\ref{theorem:main_thm}.

\begin{lemma}\label{lem:krull_dimension_fractal_gen}
Let $H$ be an $m\times q$ excitation matrix of some model, and let $I_q(H)$ be the associated determinantal ideal. If the Krull dimension $\dim R/I_q(H)=1$, then the model has a fractal generator.
\end{lemma}

\begin{proof}
We prove this by contradiction. Suppose that the model defined by $H$ has no fractal generator and that $\dim R/I_q(H)=1$. 
By Proposition~\ref{prop:coker_torsion_fractal}, the sequence
 \begin{equation}\label{eq:fractal_gen_krull}
 R^{q}\xrightarrow{\ H\ } R^{m}\to R^{m-q}
 \end{equation}
is exact. By Proposition~3.3.2 of \cite{haah_thesis}, Eq.~\eqref{eq:fractal_gen_krull} implies either $\operatorname{codim} I_q(H)\ge 2$ or $I_q(H)=R$. 

Since
$\operatorname{codim} I_q(H)=2-\dim R/I_q(H)=1,$
the first is impossible.
Suppose instead that $I_q(H)=R$. Then $R/I_q(H)=R/R=\{0\}$, the zero ring, whose Krull dimension is $-1$. This contradicts the assumption that $\dim R/I_q(H)=1$. Therefore, both possibilities lead to a contradiction, and the model with $\dim R/I_q(H) =1$  must have a fractal generator.

\end{proof}

\begin{lemma}
\label{lemma:paramagnet_algebraic}
Consider a two-dimensional translation-invariant finite-range LCM with excitation map
\[
H : \R^q \to \R^m, \qquad \R=\F[x^{\pm1},y^{\pm1}].
\]
and let $\ker H=0$ and  $\coker H^{\dagger}$ torsion free.
Then, the model is algebraically equivalent to a trivial paramagnet, i.e. local checks become
\[
 \Phi^{(i)}_{\vec x}(\tau)=-\tau^{i}_{\vec x}.
\]
\end{lemma}

\begin{proof}

Since $\ker H=0$, and $\coker H^{\dagger}$ is torsion free, by rank-nullity  we have that $\coker H^{\dagger}=0$, that is $\im H^{\dagger}=R^q$. In other words, $e_i \in \im H^{\dagger}$, so each row generates the unit ideal. Therefore, our problem is to convert each row that generates the unit ideal into the unit vector using elementary column operations on $H^{\dagger}$. This procedure is known as `unimodular completion', and there are explicit algorithms to perform this \cite{PARK2004209}. Thus \[
H\sim \begin{pmatrix}
    I_q\\
    0
\end{pmatrix},\] 
where \(I_q\) is the \(q\times q\) identity matrix.
\end{proof}

\begin{remark}
      We note that the model of Lemma~\ref{lemma:paramagnet_algebraic} --- that is, a model with $\ker H = 0$ and $\coker H^\dagger$ torsion-free --- is algebraically equivalent to a paramagnet. However, this is distinct from the paramagnet appearing in Lemma~\ref{lemma:paramagnet}, which has \(\ker H=0\) and \(\coker H=0\). The distinction is that here both row and column operations are required to bring the model into paramagnetic form. Consequently, the free-energy density of the original model is, in general, different from that of a paramagnet. In contrast, for the model in Lemma~\ref{lemma:paramagnet}, only column operations are required, and hence its free-energy density is identical to that of a paramagnet.
\end{remark}

\begin{remark}
One can show that $\coker H^{\dagger}=0$, $\ker H=0 \implies \Tor\coker H=0$, and hence these models cannot possess a fractal generator.
\end{remark}

\begin{remark}
 We note that $\Tor \coker H^{\dagger}=0$ and $\ker H=0$  iff $I_q(H)$ is a unit ideal.
 This follows from standard properties of Fitting ideals, see Corollary-Definition 20.4 in \cite{Eisenbud}.
\end{remark}

\begin{restated}[Blockwise coarse-grained annihilator]{Lemma}{lem:coarse_grain_annihilator_short}
Let $H$ be an $m\times q$ excitation map that does not admit a fractal generator, such that $\ker H=\{0\}$ and $\Tor \coker H^{\dagger}\neq 0$.
Then there exists a finite coarse-graining
\[
    R'=\mathbb F_2[x'^{\pm1},y'^{\pm1}]
    \subset R,
    \qquad
    x'=x^b,\quad y'=y^b,
\]
such that for the coarse-grained matrix \(H^\dagger_{\mathrm{coarse}}\),
\[
    \operatorname{ann}_{R'}
    \operatorname{coker}H^\dagger_{\mathrm{coarse}}
    =
    (1+x',1+y').
\]
\end{restated}

\begin{proof}
The proof of this lemma is analogous to that of Theorem~4.2 in Ref.~\cite{haah_thesis}. Let
\[
M=\coker H^\dagger.
\]
We aim to apply Lemma~4.2.3 of Ref.~\cite{haah_thesis} to \(M\). For this, it is sufficient to show that
\[
\ann_R M\subsetneq R
\qquad\text{and}\qquad
\dim R/\ann_R M=0.
\]
We note that, under our convention, \(\dim R/J=-1\) when \(J=R\). Hence, \(\dim R/\ann_R M=0\) already implies that \(\ann_R M\subsetneq R\) is a proper ideal. It therefore suffices to show that
\[
\dim R/\ann_R M=0.
\]
Rather than working directly with \(\ann_R M\), we consider the determinantal ideal \(I_q(H^\dagger)\). By Proposition~20.7 of Ref.~\cite{Eisenbud}, \(I_q(H^\dagger)\) is the initial Fitting ideal of \(M\), and has the same radical as its annihilator:
\[
\sqrt{I_q(H^\dagger)}
=
\sqrt{\ann_R M}.
\]
Consequently,
\[
\dim R/\ann_R M
=
\dim R/I_q(H^\dagger).
\]
It therefore remains to show that \(\dim R/I_q(H^\dagger)=0\).

Since taking the adjoint only applies the involution
\(x\mapsto x^{-1}\), \(y\mapsto y^{-1}\), we have
\[
I_q(H^\dagger)\cong I_q(H),
\]
and hence
\[
\dim R/I_q(H^\dagger)=\dim R/I_q(H).
\]
The latter can take values \(-1,0,1,2\). Since \(\ker H=0\),
\[
\dim R/I_q(H)\neq2.
\]
Moreover, since \(H\) has no fractal generator, Lemma~\ref{lem:krull_dimension_fractal_gen} implies that
\[
\dim R/I_q(H)\neq1.
\]
Finally, suppose that \(\dim R/I_q(H)=-1\). Then \(I_q(H)=R\), and hence
\[
\im H^\dagger=R^q,
\]
so that \(\coker H^\dagger=0\).
This contradicts the assumption that \(\Tor(\coker H^\dagger)\neq0\) (by rank-nullity; see Lemma~\ref{lemma:paramagnet_algebraic}). Therefore,
\[
\dim R/I_q(H^\dagger)
=
\dim R/I_q(H)
=
0\implies \dim R/\ann_R M=0.
\]

Finally, we can apply Lemma~4.2.3 from \cite{haah_thesis} to \(M\). There exists an integer \(b\geq 1\) such that, for
\[
R'=\mathbb F_2[x^{\pm b},y^{\pm b}],
\]
we have
\[
\ann_{R'} M
=
(x^b+1,y^b+1).
\]

Defining \(x'=x^b\) and \(y'=y^b\), we coarse-grain \(H^\dagger\) to obtain
\(H^\dagger_{\mathrm{coarse}}\) over \(R'\). By construction,
\[
\coker H^\dagger_{\mathrm{coarse}}
\cong
\coker H^\dagger,
\]
and therefore
\[
\ann_{R'}
\coker H^\dagger_{\mathrm{coarse}}
=
(1+x',1+y').
\]
\end{proof}

\begin{lemma}
\label{lem:block-form}
Suppose
\[
\operatorname{ann}_R\operatorname{coker}H^\dagger
=(1+x,1+y),
\]
and choose a standard basis vector $e_1\in R^q$ such that
$[e_1]\neq [0].$
Then, after sufficient coarse-graining and elementary row and column
operations,
\[
H^\dagger
\sim
\begin{pmatrix}
1+x & 1+y & \vec a\\
0   & 0   & K
\end{pmatrix},
\]
where $\vec a$ is a row vector whose elements are generated by $(1+x,1+y)$ and $K$ is the remaining submatrix.
\end{lemma}

\begin{proof}
By Lemma~\ref{lem:directional-movers}, after sufficient coarse-graining
we obtain a matrix $\widetilde H^\dagger$ and vectors $p_x,p_y$ such that
\begin{equation}\label{eq:first_op}
    \widetilde H^\dagger p_x=(1+x)e_1,
\qquad
\widetilde H^\dagger p_y=(1+y)e_1,
\end{equation}
with $p_x$ depending only on $x$ and $p_y$ only on $y$. Now we perform  $\mathbb{F}_2$ row operations given by Lemma~\ref{lem:row-extraction-cleaning}, to get $\widetilde{H}^{\dagger}$ into the form where first row is contained in $\mathfrak{m}$. Notice that these row operations do not change relation~\eqref{eq:first_op}.

By Lemma~\ref{lem:normalize-movers}, after further coarse-graining and
elementary row and column operations, we obtain a matrix
$\widehat H^\dagger$ for which
\[
p_x=(1,0,\ldots,0)^T,
\qquad
p_y=(0,1,0,\ldots,0)^T.
\]
Hence the first two columns of $\widehat H^\dagger$ are
$(1+x)e_1$ and $(1+y)e_1$, respectively. Therefore, after final application of cleaning lemma~\ref{lem:row-extraction-cleaning}
\[
H^\dagger\sim\widehat H^\dagger=
\begin{pmatrix}
1+x & 1+y & \vec a\\
0   & 0   & K
\end{pmatrix},
\]
as claimed.
\end{proof}

\begin{restated}{Lemma}{lemma:H_sim_H_prime}
Let $H$ be an excitation map without fractal generator, and with $\ker H=0$.
Then the corresponding model is algebraically equivalent to a finite number of decoupled copies of the two-dimensional Ising models and paramagnets:
\[
H\sim H'= I_{l} \oplus \overset{k}{\bigoplus}\begin{pmatrix}
    1+x\\
    1+y
\end{pmatrix} 
\]
where $I$ is identity matrix with some integer $l$, and $k$ is the dimension of torsion submodule of $\coker H^{\dagger}$.
\end{restated}

\begin{proof}
We prove the normal form by induction on
\[
    k=\dim_{\mathbb F_2}\Tor \coker H^\dagger .
\]
where $\Tor\coker H^{\dagger}$ refers to torsion module of $\coker H^{\dagger}$. 
If $k=0$, the statement is trivial by Lemma~\ref{lemma:paramagnet_algebraic}.

Now assume that \(k>0\). By applying Lemma~\ref{lem:coarse_grain_annihilator_short}, after a
suitable coarse-graining, all nonzero classes in \(\coker H^\dagger\)
are annihilated by
\[
    \mathfrak m=(1+x,1+y).
\]
We denote the resulting coarse-grained matrix by
\(H^\dagger_{\rm coarse}\). For each unit vector $e_i$, consider its class $[e_i]\in\coker H^\dagger$. If $[e_i]\neq[0]$, then, by Lemma~\ref{lem:row-extraction-cleaning}, we can perform suitable $\mathbb{F}_2$ row operations so that the entries of the corresponding row are contained in $\mathfrak{m}$. If $[e_i]=[0]$, the entries of the corresponding row generate the unit ideal, and the row can be reduced to a paramagnetic summand by unimodular completion (see \cite{PARK2004209}).

By row operations, we take the first row to have non-trivial torsion, that is $[e_1]\neq 0$, and perform row operations to enforce all elements of first row are generated by $\mathfrak{m}$.
To begin with, we use Lemma~\ref{lem:block-form} to bring the matrix into the form
\begin{equation}
H^\dagger
\sim
\begin{pmatrix}
1+x & 1+y & \vec a\\
0   & 0   & K
\end{pmatrix},
\end{equation}
where $\vec a$ is a row vector contained in $\mathfrak{m}$ and $K=(K_{ij})$ is the remaining submatrix. 

Since every entry of the first row lies in $\mathfrak{m}$, each entry $a_j$ of $\vec a$ can be written as $ a_j=(1+x)f_j+(1+y)g_j$
for some $f_j,g_j\in R$. Using the first two columns, elementary column
operations therefore eliminate each $a_j$. Hence,
\[H^\dagger=
    \begin{pmatrix}
        1+x&1+y&0\\
        0&0&K
    \end{pmatrix}.\]
\noindent
We have therefore split off one copy of the two-dimensional Ising excitation map:
\[
    H^\dagger
    \sim
    H^{\dagger}_{\mathrm{Ising}}\oplus K,
    \qquad
    H^{\dagger}_{\mathrm{Ising}}
    =
    \begin{pmatrix}
        1+x&1+y
    \end{pmatrix}.
\]
Taking cokernels, and noting that row and column operations leave
\(\coker H^\dagger\) unchanged up to isomorphism, we obtain
\[
    \coker H^\dagger
    \cong
    \coker H^{\dagger}_{\mathrm{Ising}}
    \oplus
    \coker K.
\]
Since
\[
   \coker  H^{\dagger}_{\mathrm{Ising}}
    \cong
    R/(1+x,1+y)
    \cong
    \mathbb F_2,
\]
we obtain
\[
    \dim_{\mathbb F_2}\Tor \coker K
    =
    \dim_{\mathbb F_2}\Tor \coker H^\dagger-1.
\]
This proves that the induction parameter drops by one. 
Iterating this step on $K$ requires, at each stage, a further
application of coarse graining which acts on the whole matrix,
including the split-off Ising summands. By Lemma~\ref{lem:ising_single}, each such coarse-grained
summand is equivalent to a single Ising block direct sum with an
identity matrix (which later gets absorbed into $I_\ell$).
Carrying out this step on 
$K$ iteratively, until the dimension of the torsion module drops to zero, we obtain
\[
    H^\dagger
    \sim
    \left(
        \bigoplus_{i=1}^k
        \begin{pmatrix}
            1+x&1+y
        \end{pmatrix}
    \right)
    \oplus K_0,
\]
where $\Tor \coker K_0=0$ and $\ker K_0^{\dagger}=0$. By Lemma \ref{lemma:paramagnet_algebraic}, $K^{\dagger}_0$ can be reduced to paramagnet under row and column operations, and so
\[
K_0\sim (I_\ell\; 0).
\]

\noindent Consequently,
\[
    H^\dagger
    \sim
    \left(
        \bigoplus_{i=1}^k
        \begin{pmatrix}
            1+x&1+y
        \end{pmatrix}
    \right)
    \oplus I_\ell .
\]
Taking adjoints and multiplying the respective rows by $x$ and $y$, gives the equivalent stabilizer-column form
\[
    H
    \sim
    \left(
        \bigoplus_{i=1}^k
        \begin{pmatrix}
            1+x\\
            1+y
        \end{pmatrix}
    \right)
    \oplus I_\ell .
\]
which finishes our proof.

\end{proof}

\section{Proof of normal form for the excitation map}

In this section, we explicitly simplify the matrix $H$ by means of coarse graining, row and column operations.
It will often be more convenient to track these operations through
vectors $p,s$ satisfying
\[
Hp=s.
\]
We therefore use the following convention. A row operation on $H$
acts in the same way on $s$,
\[
Hp=s
\quad\Longrightarrow\quad
EHp=Es,
\]
whereas a column operation corresponds to a change of basis of $p$,
\[
Hp=s
\quad\Longrightarrow\quad
(HE)(E^{-1}p)=s.
\]
Thus operations described below in terms of $p$ are understood as the
corresponding column operations on $H$. If several vectors satisfy
equations with the same $H$, the same change of basis is applied to
all of them. 

Similarly, upon coarse-graining, the vector $e_i$ itself becomes, with
coarse-grained variable $X=x^c$, a vector $E_i$ with a single nonzero
entry equal to a monomial unit $u\in R^\times$. We rescale the
corresponding row of $H$ by $u^{-1}$, which leaves $p$ unchanged and
turns $E_i$ into a standard basis vector, again denoted $e_i$. Thus,
throughout this section, we perform this identification implicitly
and write
\[
(1+x^c)e_i\longmapsto(1+X)e_i.
\]

Finally, we denote by $H_i$ the matrix obtained after the $i$-th step
of the proof. A diagrammatic summary of the operations performed on
$H_i$ and the corresponding vectors is given at the end of each lemma.
\begin{lemma}[Cleaning lemma, cf.\ Lemma III.5 of \cite{Haah_2017}]
\label{lem:row-extraction-cleaning}
Let $R=\mathbb F_2[x^{\pm1},y^{\pm1}]$, $\mathfrak m=(1+x,1+y)$, and let
$H^\dagger$ be an $r\times s$ matrix over $R$ such that
$\operatorname{ann}_R\operatorname{coker}H^\dagger=\mathfrak m$. For every
nonzero class $[e_i]\in\operatorname{coker}H^\dagger$, there exists a row
operation $E\in GL(r;\mathbb F_2)$, affecting only row $i$ and leaving
every other row unchanged, such that $Ee_i=e_i$ and every entry in row
$i$ of $EH^\dagger$ belongs to $\mathfrak m$.
\end{lemma}

\begin{proof}
Let $A:=H^\dagger|_{x=1,y=1}$ and $W:=\im A\subseteq\mathbb
F_2^r$. Since $\mathfrak m$ annihilates $\operatorname{coker}H^\dagger$,
$\operatorname{coker}H^\dagger\cong\operatorname{coker}A$ canonically,
so $[e_i]\neq0$ means $e_i\notin W$. Extend a basis of $W$ by $e_i$ to
a basis of $\mathbb F_2^r$, and let $\ell$ be the coordinate functional
dual to $e_i$ in this basis, so that $\ell(W)=0$ and $\ell(e_i)=1$.

Define $E\in GL(r;\mathbb F_2)$ by replacing row $i$ with
$\sum_j\ell_j\,\mathrm{row}_j$ and leaving every other row unchanged;
since $\ell_i=1$, this is a sequence of elementary row additions.
Because column $i$ of $E$ has entries $E_{k,i}=\delta_{k,i}$ (as row
$k\neq i$ of $E$ is the identity row, and $E_{i,i}=\ell_i=1$), we get
$Ee_i=e_i$. For row $i$ of $EA$: $(EA)_{i,j}=\sum_k\ell_k
A_{k,j}=\ell(Ae_j)=0$ since $Ae_j\in W$ and $\ell(W)=0$. Hence row $i$
of $EA$ vanishes, i.e.\ every entry in row $i$ of $EH^\dagger$ lies in
$\ker(R\to\mathbb F_2,\,x,y\mapsto1)=\mathfrak m$.
\end{proof}

\begin{lemma}

\label{lem:directional-movers}
Let
$R=\mathbb F_2[x^{\pm1},y^{\pm1}]$
and let $H^{\dagger}$ be $q\cross m$ matrix over $R$, such that 
$\operatorname{ann}\coker H^\dagger=(1+x,\,1+y).$
and choose a standard basis vector $e_1\in R^q$ such that
$[e_1]\neq [0] \in \coker H^{\dagger}$. Then, after sufficient
coarse-graining, there exist vectors $p_x,p_y$ such that
\[
H'^\dagger p_x=(1+X)e_1,
\qquad
H'^\dagger p_y=(1+Y)e_1,
\]
with
\[
p_x\in\mathbb F_2[X^{\pm1}]^M,
\qquad
p_y\in\mathbb F_2[Y^{\pm1}]^M,
\]
$M$ being the number of degrees of freedom of the enlarged unit cell,
and with the coarse translation variables already relabelled as $X,Y$.
\end{lemma}

\begin{proof}
Since $1+x,1+y\in\operatorname{ann}\operatorname{coker}H^\dagger,$
choose finitely supported vectors $p_{x,1},p_{y,1}\in R^m$ such that
\[
H_1p_{x,1}=(1+x)e_1,
\qquad
H_1p_{y,1}=(1+y)e_1,
\qquad
H_1:=H^\dagger.
\]

\medskip
\noindent
\textbf{Operation (Index $1\to2$: telescope and coarse-grain in $y$).}
Since $p_{x,1}$ is finitely supported, its $y$-exponents lie in some
interval $[a,b]$. Choose $c_2>b-a.$
Before coarse-graining in the $y$-direction, telescope $p_{y,1}$ over
$c_2$ translates. Since
\[
H_1p_{y,1}=(1+y)e_1,
\]
we have
\[
H_1\Big((1+y+\cdots+y^{c_2-1})p_{y,1}\Big)
=
(1+y^{c_2})e_1.
\]
Define
\[
\widetilde p_{y,1}
:=
(1+y+\cdots+y^{c_2-1})p_{y,1}.
\]
Now set $Y=y^{c_2}$ and decompose the ring as
\[
R=\bigoplus_{j=0}^{c_2-1}
y^{a+j}\mathbb F_2[x^{\pm1},Y^{\pm1}],
\]
corresponding to enlarging the unit cell by a factor $c_2$ in the $y$-direction and shifting it by $a$. Since the entire $y$-support of $p_{x,1}$ lies among these representatives, its coarse-grained image has no dependence on $Y$. Applying coarse graining and relevant row operations gives us $H_2$ from
$H_1$ and carries
\[
p_{x,1}\longmapsto
p_{x,2}\in\mathbb F_2[x^{\pm1}]^{c_2m},
\]
with no dependence on $Y$, since the entire $y$-support of
$p_{x,1}$ fits inside a single new unit cell. It also carries
$\widetilde p_{y,1}$ to a vector $p_{y,2}$ in the enlarged domain
satisfying
\[
H_2p_{y,2}=(1+Y)e_1,
\]
where row scaling has been performed according to convention.

\noindent
\textbf{Operation (Index $2\to3$: telescope and coarse-grain in $x$).}
Inspecting $p_{y,2}$: its finite $x$-support lies in
some interval $[c,d]$. Fix $c_1>d-c$. Then, telescope $p_{x,2}$ over $c_1$
translates:
\[
H_2 \widetilde{p}_{x,2}=H_2\Big((1+x+\cdots+x^{c_1-1})p_{x,2}\Big)
=(1+x^{c_1})e_1.
\]
Now set $X=x^{c_1}$ and coarse-grain in the $x$-direction by enlarging
the unit cell by a factor $c_1$ and shifting it by $c$. Coarse-graining $H_2,\widetilde{p}_{x,2},p_{y,2}$
gives us
\[
H_3p_{x,3}=(1+X)e_1,
\qquad
H_3p_{y,3}=(1+Y)e_1,
\]
with
\[
p_{x,3}\in\mathbb F_2[X^{\pm1}]^M,
\qquad
p_{y,3}\in\mathbb F_2[Y^{\pm1}]^M.
\]
Indeed, the $y$-support of $p_{x,1}$ was absorbed in the first
coarse-graining, while the $x$-support of $p_{y,2}$ is absorbed in the
second. Setting $H'^{\dagger}=H_3$, we finish the proof.

\medskip
\noindent\textbf{Summary.}
\[
H_1
\xrightarrow{\substack{\text{coarse-grain in }y\\ Y=y^{c_2}}}
H_2
\xrightarrow{\substack{\text{coarse-grain in }x\\ X=x^{c_1}}}
H_3
\]

\[
p_{x,1}
\xrightarrow{\substack{\text{coarse-grain}\\\text{in }y}}
p_{x,2}
\xrightarrow{\substack{\text{multiply by }1+x+\cdots+x^{c_1-1}\\
\text{and coarse-grain in }x}}
p_{x,3}=p_x
\]

\[
p_{y,1}
\xrightarrow{\substack{\text{multiply by }1+y+\cdots+y^{c_2-1}\\
\text{and coarse-grain in }y}}
p_{y,2}
\xrightarrow{\substack{\text{coarse-grain}\\\text{in }x}}
p_{y,3}=p_y
\]
\end{proof}

\begin{lemma}
\label{lem:normalize-movers}
Let $R=\mathbb F_2[x^{\pm1},y^{\pm1}]$,
$\mathfrak m=(1+x,1+y)$,
and suppose $\operatorname{ann}_R\operatorname{coker}H^\dagger=\mathfrak m$.
Suppose further that row 1 lies in $\mathfrak{m}$,
so that $[e_1]\neq 0 \in \coker H^{\dagger}$. 
Suppose there are vectors
\[
p_x\in\mathbb F_2[x^{\pm1}]^M,
\qquad
p_y\in\mathbb F_2[y^{\pm1}]^M
\]
satisfying
\[
H^\dagger p_x=(1+x)e_1,
\qquad
H^\dagger p_y=(1+y)e_1.
\]
Then, after a further coarse-graining, row and column operations we can obtain
\[
H'^\dagger\,p'_x=(1+X)e_1,
\qquad
H'^\dagger\,p'_y=(1+y)e_1
\]
where
\[
p'_x=\epsilon_1,
\qquad
p'_y=\epsilon_2.
\]
where $\epsilon_1$ and $\epsilon_2$ denote the first and second unit
vectors in the domain of $H^\dagger$, respectively, and $X$ is the
coarse-grained variables corresponding to $x$. We use the notation
$\epsilon_i$ to distinguish these from the unit vectors $e_i$ in the
codomain of $H^\dagger$.
\end{lemma}

\begin{proof}
Set $A_x:=\mathbb F_2[x^{\pm1}]$, $A_y:=\mathbb F_2[y^{\pm1}]$, and 
\[
H_1:=H^\dagger,
\qquad
p_{x,1}:=p_x\in A_x^M,
\qquad
p_{y,1}:=p_y\in A_y^M.\]

\medskip
\noindent
\textbf{Operation (Index $1\to2$).}
Since $A_x=\mathbb F_2[x^{\pm1}]$
is a principal ideal domain, elementary operations over $A_x$ reduce
$p_{x,1}$ to
\[
(g,0,\ldots,0)^T,
\]
where $g\in A_x$ is a greatest common divisor of the components of
$p_{x,1}$. The  same row operations are
applied to $p_{y,1}$, and the corresponding
column operations are applied to $H_1$.

Let $h$ be the first entry of the first row of $H_2$, where $H_2$ is obtained by applying corresponding column operations to $H_1$. Then $hg=1+x$.
Moreover, $h\in\mathfrak m$, since column operations preserve the
property that the first row lies in $\mathfrak m$. Since $1+x$ is
irreducible, either $g$ is a unit or $g$ is associated to $1+x$.
The latter would force $h$ to be a unit, contradicting
$h\in\mathfrak m$. Hence $g$ is a unit, and after rescaling,
\[
p_{x,2}=(1,0,\ldots,0)^T=\epsilon_1.
\]
Writing $p_{y,2}$ for the vector obtained from $p_{y,1}$ under the same
row operations, we consequently have
\[
H_2p_{x,2}=(1+x)e_1,
\qquad
H_2p_{y,2}=(1+y)e_1.
\]
In particular, since $p_{x,2}=\epsilon_1$, the first column of $H_2$
is exactly
\[
(1+x)e_1.
\]

\textbf{Operation (Index $2\to3$).} The operations used above have coefficients in $A_x$. So $p_{y,2}$
may now have mixed $x,y$-dependence. It remains finitely supported in $x$: only finitely many powers of
$x$ appear in it with nonzero coefficient. Write $[d_-,d_+]$ for the smallest interval of exponents
containing all of them.

Coarse-grain in $x$ with $X=x^{\max(0,d_+)-\min(0,d_-)+2}$, using the representatives
\[x^{\min(0,d_-)},\ldots,x^{\max(0,d_+)+1}.\] 
This window contains the exponent $0$, every exponent where $p_{y,2}$ is non-zero, and one extra exponent, $\max(0,d_+)+1$, lying just past both the support of $p_{y,2}$ and $0$. Since $p_{y,2}$'s support is $[d_-,d_+]$, its coefficient at $\max(0,d_+)+1$ is $0$.

Let $\widetilde p_{x,3},\widetilde p_{y,3}\in A_y^{M'}$ be the coarse representations of
$(1+x+\cdots+x^{\max(0,d_+)+1-\min(0,d_-)})p_{x,2}$ and of $p_{y,2}$. Coarse-graining splits the original
coordinate $1$ (where $p_{x,2}=\epsilon_1$ lives) into one new coordinate for each representative
$x^{\min(0,d_-)},\ldots,x^{\max(0,d_+)+1}$. Let $t$ be the new coordinate coming from coordinate $1$ at
representative $x^{\max(0,d_+)+1}$. Then $(\widetilde p_{x,3})_t=1$, while $(\widetilde p_{y,3})_t=0$.

For every $i\ne t$, apply the elementary domain operation $z_i\mapsto z_i+(\widetilde p_{x,3})_i\,z_t$.
Under this operation, $\widetilde p_{x,3}$ transforms entrywise as $(\widetilde p_{x,3})_i\mapsto
(\widetilde p_{x,3})_i+(\widetilde p_{x,3})_i(\widetilde p_{x,3})_t=0$ for $i\ne t$, clearing every
nonpivot entry and leaving a standard basis vector at $t$; $\widetilde p_{y,3}$ transforms as
$(\widetilde p_{y,3})_i\mapsto(\widetilde p_{y,3})_i+(\widetilde p_{x,3})_i(\widetilde p_{y,3})_t$, and
since $(\widetilde p_{y,3})_t=0$ this added term vanishes identically, so $\widetilde p_{y,3}$ is left
completely unchanged. Had the pivot instead been placed at $d_+$, the natural first guess, this term
would generally be nonzero. It could then carry $X$-dependence into $p_{y,3}$, since entries
$(\widetilde p_{x,3})_i$ for $i$ in a wrapped-around block can equal $X$ rather than $1$. This is why the
pivot was placed at $\max(0,d_+)+1$ instead of $d_+$.

Write $p_{x,3}$ and $p_{y,3}$ for $\widetilde p_{x,3}$ and $\widetilde p_{y,3}$ after these operations.
Apply the corresponding inverse column operations, then permute coordinate $t$ to position $1$, to
obtain $H_3,p_{x,3},p_{y,3}$ with
\[
H_3p_{x,3}=(1+X)e_1,
\qquad
H_3p_{y,3}=(1+y)e_1,
\]
\[
p_{x,3}=\epsilon_1,
\qquad
p_{y,3}=(0,\beta_2,\ldots,\beta_{M'})^T\in A_y^{M'},
\]
where the $0$ in the first entry of $p_{y,3}$ is exactly $(\widetilde p_{y,3})_t=0$, now moved to
position $1$, and $(H_3)_{1,1}=1+X$.

By $\mathbb{F}_2$ row operations, we can ensure that row $1$ of $H_3$
lies in $\mathfrak m$- see Lemma~\ref{lem:row-extraction-cleaning}. Such row operations do not change $p_{x,3},p_{y,3}$.
Hence, for
$j=2,\ldots,M'$,
\[
(H_3)_{1,j}=(1+X)f_j(X,y)+(1+y)g_j(X,y).
\]
Row $1$ of $H_3p_{y,3}=(1+y)e_1$ reads
\[
\sum_{j=2}^{M'}\Big[(1+X)f_j+(1+y)g_j\Big]\beta_j=1+y.
\]
Apply the $\mathbb F_2$-algebra homomorphism $\varphi:R\to A_y$,
$\varphi(X)=1$, $\varphi(y)=y$ (well defined since $R=A_y[X^{\pm1}]$).
Since $\beta_j\in A_y$ is fixed by $\varphi$ and $\varphi(1+X)=0$
exactly,
\[
\sum_{j=2}^{M'}(1+y)\,g_j(1,y)\,\beta_j(y)=1+y
\quad\Longrightarrow\quad
\sum_{j=2}^{M'}k_j(y)\,\beta_j(y)=1,
\qquad k_j:=g_j(1,y),
\]
cancelling $1+y\ne0$ in the domain $A_y$. Thus
$(0,\beta_2,\ldots,\beta_{M'})$ generate the unit ideal of $A_y$.

\noindent
\textbf{Operation (Index $3\to4$).}
Since $A_y$ is a PID and
$(0,\beta_2,\ldots,\beta_{M'})$ generates the unit ideal, elementary
column operations over $A_y$ bring
$p_{y,3}$ to
\[
p_{y,4}=(0,1,0,\ldots,0)^T
=\epsilon_2.
\]
These operations do not touch the first coordinate, so under the same operations
\[
p_{x,3}\to p_{x,4}=\epsilon_1.
\]
Writing $H_4$ for the matrix obtained from $H_3$ by the corresponding
column operations, we still have
\[
H_4p_{x,4}=(1+X)e_1,
\qquad
H_4p_{y,4}=(1+y)e_1.
\]
Setting $H'^\dagger=H_4$, $p'_x=\epsilon_1$, and $p'_y=\epsilon_2$ completes the proof.

\medskip
\noindent\textbf{Summary.}
\[
\begin{aligned}
H_1
&\xrightarrow[\text{normalize }p_{x,1}]
{\text{elementary column operations over }A_x}
H_2
\xrightarrow[\text{coarse-grain in }x,\text{ then pivot at }t]
{\text{telescope and coarse-grain}}
H_3\\
&\xrightarrow[\text{coordinates }2,\ldots,M'\text{ only}]
{\text{elementary column operations over }A_y}
H_4.
\end{aligned}
\]

\[
p_{x,1}
\xrightarrow{\text{normalize}}
\epsilon_1
\xrightarrow{\substack{\text{multiply by }1+x+\cdots+x^{c-1},\\\text{coarse-grain, and pivot at }t}}
\epsilon_1
\xrightarrow{\text{operations on coordinates }2,\ldots,M'}
\epsilon_1.
\]

\[
p_{y,1}
\xrightarrow{\text{same basis changes}}
p_{y,2}
\xrightarrow{\text{coarse-grain in }x\text{, then pivot at }t}
(0,\beta_2,\ldots,\beta_{M'})^T
\xrightarrow{\text{PID reduction}}
\epsilon_2.
\]

\end{proof}

\begin{lemma}[Coarse-graining of a single Ising block]
\label{lem:ising_single}
Let $H^\dagger_{\mathrm{Ising}}=\begin{pmatrix}1+x & 1+y\end{pmatrix}$ over
$R=\mathbb F_2[x^{\pm1},y^{\pm1}]$, and let
$R'=\mathbb F_2[X^{\pm1},Y^{\pm1}]\subset R$ be a coarse-graining
subring, $X=x^a$, $Y=y^b$, of index $n=ab$. Let $H'^\dagger$ be the
$n\times 2n$ matrix over $R'$ representing $H^\dagger_{\mathrm{Ising}}$
after this coarse-graining. Then
\[
H'^\dagger \;\sim\; \begin{pmatrix}1+X & 1+Y\end{pmatrix} \oplus I_{n-1}.
\]
\end{lemma}

\begin{proof}
The proof is structured as follows: we first describe the entries of $H'^\dagger$ explicitly (\emph{Structure of the matrix}); we then choose $n-1$ of its columns to serve as pivots (\emph{Choice of pivot columns}); we construct a matrix $P$ encoding row operations that turn these pivot columns into standard basis vectors, and show that the row of $H'^\dagger$ not used as a pivot becomes the sum of all its rows (\emph{Row operations}); we use the pivot columns to clear every other column by column operations (\emph{Column operations}); and we conclude by removing the resulting zero columns. The guiding example is provided along the proof.

\textbf{Structure of the coarse-grained matrix.} Write $n=ab$. Coarse-graining by $X=x^a$, $Y=y^b$ makes $R$ a free
$R'$-module with basis $\{x^iy^j:0\le i<a,\ 0\le j<b\}$; we index this basis
by pairs $(i,j)$. The single row of $H^\dagger_{\rm Ising}$ becomes $n$ rows, one per $(i,j)$, and each of its two columns becomes $n$ columns,
one per $(i,j)$. Since $x\cdot x^iy^j=x^{i+1}y^j$ for $i<a-1$ and
$x\cdot x^{a-1}y^j=X\,y^j$, the $x$-bit column at $(i,j)$ has an entry $1$ in
row $(i,j)$, together with
\begin{itemize}
  \item an entry $1$ in row $(i+1,j)$ if $i<a-1$ (the shift stays in the same
        coarse cell), or
  \item an entry $X$ in row $(0,j)$ if $i=a-1$ (the shift spills into the
        next coarse cell).
\end{itemize}
The $y$-bit column at $(i,j)$ is the same with $j$, $b$, $Y$ in place of $i$,
$a$, $X$. We call a column \emph{internal} in the first case and
\emph{wrapping} in the second. The sum of the entries of a column is
therefore $0$ for the $b(a-1)+a(b-1)$ internal columns, $1+X$ for the $b$
wrapping $x$-columns, and $1+Y$ for the $a$ wrapping $y$-columns. Furthermore, we say a column \emph{touches} a row when its entry there is non-zero.

As a guiding example, take $a=b=2$, so that $n=4$, with $X=x^2$ and $Y=y^2$. Order the pairs as
\[
(0,0),\qquad (0,1),\qquad (1,0),\qquad (1,1).
\]
Write $x_{(i,j)}$ and $y_{(i,j)}$ for the $x$-bit and $y$-bit columns at $(i,j)$, respectively. Labelling each column this way gives
\[
H'^\dagger=\left(
\begin{array}{cccc|cccc}
\scriptstyle x_{(0,0)}&\scriptstyle x_{(0,1)}&\scriptstyle x_{(1,0)}&\scriptstyle x_{(1,1)}&\scriptstyle y_{(0,0)}&\scriptstyle y_{(0,1)}&\scriptstyle y_{(1,0)}&\scriptstyle y_{(1,1)}\\
\hline
1&0&X&0&1&Y&0&0\\
0&1&0&X&1&1&0&0\\
1&0&1&0&0&0&1&Y\\
0&1&0&1&0&0&1&1
\end{array}
\right)
\]

Columns $x_{(0,0)}, x_{(0,1)}, y_{(0,0)}, y_{(1,0)}$ are internal; columns $x_{(1,0)}, x_{(1,1)}$ are $x$-wrapping and columns $y_{(0,1)}, y_{(1,1)}$
are $y$-wrapping.

\textbf{Choice of pivot columns.} Choose the following $n-1$ internal columns,
in this order: first the $x$-columns at $(i,0)$ for $i=0,\dots,a-2$, which
link $(i,0)$ to $(i+1,0)$; then, for $j=0,\dots,b-2$ in turn, the
$y$-columns at $(i,j)$ for all $i$, which link $(i,j)$ to $(i,j+1)$. This
gives $(a-1)+a(b-1)=n-1$ columns. Each of them has a $1$ in a row that no
earlier column in the list touches:
row $(i+1,0)$ for the $x$-column at
$(i,0)$, and row $(i,j+1)$ for the $y$-column at $(i,j)$. Indeed, the
earlier columns touch only rows $(i',0)$ with $i'\le i$ in the first case,
and only rows $(i',j')$ with $j'\le j$ or rows $(i',j+1)$ with $i'\ne i$ in
the second. Consequently these columns are linearly independent over $\F$:
in any nontrivial $\F$-combination of them, the last column in the list that
occurs contributes a $1$ in a row that no other occurring column touches, so
the combination is nonzero.

In the guiding example, the pivot columns are, in order, $x_{(0,0)}$,
$y_{(0,0)}$ and $y_{(1,0)}$:
\[
\left(
\begin{array}{c|c|c}
\scriptstyle x_{(0,0)}&\scriptstyle y_{(0,0)}&\scriptstyle y_{(1,0)}\\
\hline
1&1&0\\
0&1&0\\
1&0&1\\
0&0&1
\end{array}
\right).
\]
Column $x_{(0,0)}$ touches rows $(0,0)$ and $(1,0)$; column $y_{(0,0)}$ is
the first to touch row $(0,1)$; column $y_{(1,0)}$ is the first to touch
row $(1,1)$.

\textbf{Row operations.} We now want to construct a matrix $P\in GL_n(\F)$ encoding a sequence of elementary row operations over $\F$, such that $PH'^\dagger$ performs these row operations on $H'^\dagger$ and, in particular, turns the $n-1$ chosen columns into the first $n-1$ standard basis vectors.

We construct $P$ as follows. Let $\sigma=(1,\dots,1)$, so that $\sigma v$ is the sum of the entries of $v\in\F^n$. Every chosen pivot column has two entries equal to $1$, so $\sigma$ vanishes on it. The chosen columns are therefore $n-1$ linearly independent vectors in $\ker\sigma$, which has dimension $n-1$, so they form a basis of $\ker\sigma$. Write these columns $t_1,\dots,t_{n-1}$, in the order chosen above, and adjoin the vector $e_{(0,0)}\in\F^n$ with a
$1$ in the row labelled $(0,0)$ and $0$ in every other row, for which
$\sigma e_{(0,0)}=1$. Together these give a basis of $\F^n$. Form the $n\times n$ matrix with these basis vectors as its columns,
\[
\begin{pmatrix}
\uparrow & & \uparrow & \uparrow\\
t_1 & \cdots & t_{n-1} & e_{(0,0)}\\
\downarrow & & \downarrow & \downarrow
\end{pmatrix},
\]
which is invertible since its columns are a basis. Now, define $P$ to be its inverse. Obviously $P$ is itself invertible, and hence represents
valid row operations over $\F$.

By construction, $P$ sends each $t_k$ to the standard basis vector $e_k$ and sends $e_{(0,0)}$ to $e_n$; applying $P$ to $H'^\dagger$ therefore turns the chosen columns into the first $n-1$ standard basis vectors, as wanted. It remains to identify the last row of $P$: since $P$ sends every $t_k$ to a vector with last entry $0$, the last row of $P$ vanishes on $\ker\sigma$; and since $Pe_{(0,0)}=e_n$, the last row of $P$ equals $1$ on $e_{(0,0)}$. Only $\sigma$ has both properties, so the last row of $P$ is $\sigma$. Hence the last row of $PH'^\dagger$ is the sum of all rows of $H'^\dagger$: it is $0$ on internal columns, $1+X$ on the columns wrapping in $i$, and $1+Y$ on the columns wrapping in $j$.

In the guiding example, bringing the pivot columns $x_{(0,0)}$, $y_{(0,0)}$,
$y_{(1,0)}$ to the front,
\[
P=\begin{pmatrix}0&0&1&1\\0&1&0&0\\0&0&0&1\\1&1&1&1\end{pmatrix},
\qquad
PH'^\dagger=
\left(
\begin{array}{ccc|ccccc}
\scriptstyle x_{(0,0)}&\scriptstyle y_{(0,0)}&\scriptstyle y_{(1,0)}&\scriptstyle x_{(0,1)}&\scriptstyle x_{(1,0)}&\scriptstyle x_{(1,1)}&\scriptstyle y_{(0,1)}&\scriptstyle y_{(1,1)}\\
\hline
1&0&0&1&1&1&0&1+Y\\
0&1&0&1&0&X&1&0\\
0&0&1&1&0&1&0&1\\
0&0&0&0&1+X&1+X&1+Y&1+Y
\end{array}
\right),
\]
and the pivot columns $x_{(0,0)}$, $y_{(0,0)}$, $y_{(1,0)}$ have become the
first three standard basis vectors.

\textbf{Column operations.} Use the $n-1$ pivot columns to clear the first $n-1$ entries of every other column by $R'$-column additions. Since the pivot columns have zero last entry, the last row is unchanged. Of the $b(a-1)+a(b-1)$ internal columns, $n-1$ are pivots, and the remaining $b(a-1)+a(b-1)-(n-1)=(a-1)(b-1)$ internal columns are now zero. The $b$ columns wrapping in $i$ now equal $(1+X)e_n$, and the $a$ columns wrapping in $j$ equal $(1+Y)e_n$.

\noindent
In the guiding example, after performing column operations, we obtain
\[
\left(
\begin{array}{ccc|ccccc}
\scriptstyle x_{(0,0)}&\scriptstyle y_{(0,0)}&\scriptstyle y_{(1,0)}&\scriptstyle x_{(1,0)}&\scriptstyle x_{(1,1)}&\scriptstyle y_{(0,1)}&\scriptstyle y_{(1,1)}&\scriptstyle x_{(0,1)}\\
\hline
1&0&0&0&0&0&0&0\\
0&1&0&0&0&0&0&0\\
0&0&1&0&0&0&0&0\\
0&0&0&1+X&1+X&1+Y&1+Y&0
\end{array}
\right).
\]
The first three columns are the pivot block $I_3$. In the last row, the one remaining internal column $x_{(0,1)}$ gives $0$, the two columns wrapping in $i$ give $1+X$, and the two columns wrapping in $j$ give $1+Y$.

\noindent
Finally, retain one $(1+X)e_n$ column and one $(1+Y)e_n$ column, and add
them to the remaining $b-1$ and $a-1$ copies respectively, giving
$(a-1)+(b-1)$ further zero columns. Together with the $(a-1)(b-1)$ internal
columns, this gives $n-1$ zero columns in total, so
\[
H'^\dagger\sim\bigl[\,I_{n-1}\oplus(1+X\ \ 1+Y)\ \big|\ 0_{n\times(n-1)}\bigr]
\sim(1+X\ \ 1+Y)\oplus I_{n-1}.
\]
In the guiding example, adding one copy of each duplicate column gives
\[
\left(
\begin{array}{ccc|cc|ccc}
1&0&0&0&0&0&0&0\\
0&1&0&0&0&0&0&0\\
0&0&1&0&0&0&0&0\\
0&0&0&1+X&1+Y&0&0&0
\end{array}
\right),
\]
and deleting the zero columns gives $H'^\dagger\sim(1+X\ \ 1+Y)\oplus I_{3}$.
\end{proof}

\section{Peierls' argument for copies of the Ising model}\label{sec:perls_arg}

\begin{restated}{Theorem}{thm:thermodynamics}
Let \(H\) be an excitation map with no fractal generators, satisfying
\(\ker H=\{0\}\) and \(k=\dim_{\F}\Tor(\coker(H^\dagger))\). 
\begin{enumerate}
    \item After a translation-invariant redefinition of the checks by products of translates, the free energy density of the infinite system defined by \(H\) agrees with that of a system built from \(k\) copies of the two-dimensional Ising model together with decoupled paramagnetic degrees of freedom.
\item If $k>0$, the model undergoes a finite-temperature phase transition in the sense of Gibbs-state non-uniqueness.
\end{enumerate}
\end{restated}

\begin{proof}
  By Lemma~\ref{lemma:H_sim_H_prime}, the excitation map \(H\) is equivalent to
a matrix \(H'\) describing a finite collection of decoupled Ising blocks and
paramagnet blocks, after a finite sequence of coarse-graining operations,
elementary column operations, and elementary row operations. As shown in
Proposition~\ref{prop:g_m}, these transformations may be ordered so that all
coarse-graining operations are performed first, then all column operations,
and finally all row operations.

Let \(H_{\mathrm{inter}}\) denote the model obtained from \(H\) after applying
all coarse-graining operations and all elementary column operations. These two
types of operations preserve the free energy density: coarse graining only
changes the unit cell size, and column operations are invertible relabelling
of the bit variables, which do not change the free energy density by
Proposition~\ref{prop:column_operations}. Hence
\[
f(H,\beta)=f(H_{\mathrm{inter}},\beta).
\]

Next, apply the elementary row operations that transform
\(H_{\mathrm{inter}}\) into \(H'\). Since row operations are invertible, the
matrix \(H_{\mathrm{inter}}\) can be recovered from \(H'\) by redefinition of checks in translationally invariant way.
Thus the model obtained from \(H'\) by these row operations is equivalent to
\(H_{\mathrm{inter}}\), and therefore has the same free energy density as \(H\).
This proves statement~1.

To prove statement 2, we first note that by 
Proposition~\ref{prop:col_ops}, $|g_m(\Phi_H)|=|g_m(\Phi_{H_{\mathrm{inter}}})|$.
Furthermore, note that whilst row operations do \emph{not} preserve the free energy density, they do preserve the ground-state structure by Proposition~\ref{prop:row_ops}, giving
\[
g^{\mathrm{per}}(\Phi_{H_{\mathrm{inter}}})=g^{\mathrm{per}}(\Phi_{H'}).
\]
Since $H'$ is a decoupled union of $k$ Ising blocks, each with two periodic ground states, together with paramagnet blocks, each having a unique ground state, $|g^{\rm per}(\Phi_{H'})|=2^k$, hence also $|g^{\rm per}(\Phi_{H_{\mathrm{inter}}})|=2^k$. By Lemma~\ref{lemma:peierls}, $g_m(\Phi_{H_{\mathrm{inter}}})=g^{\rm per}(\Phi_{H_{\mathrm{inter}}})$, so $|g_m(\Phi_{H_{\mathrm{inter}}})|=2^k$, and hence $|g_m(\Phi_H)|=2^k$.  By Lemma~\ref{lemma:peierls}, it follows that $H$, $H_{\mathrm{inter}}$, and $H'$ all satisfy Peierls' condition.

As the infinite system defined by $H$ satisfies Peierls' condition and has $2^k$ ground states with $k>0$, it undergoes a finite-temperature phase transition, by the Pirogov--Sinai theorem (see Chapter~7 of \cite{FriedliVelenik2017}, Theorem~7.41; see also \cite{Zahradnik1984}).

\end{proof}

\section{Analogy between quantum and classical models}\label{app:analog}

In this appendix, we compare the notion of equivalence for quantum stabilizer codes with that introduced for our classical codes. We begin by recalling that topological stabilizer CSS codes can be represented by a dual exact sequence and compare this sequence with its counterpart in the classical limit. We then show that the dual sequence for topological stabilizer CSS codes can be generalized to arbitrary stabilizer codes, not necessarily of CSS type, and explain why the analogous generalization is meaningless for classical codes. Finally, we recall Haah's symplectic rules for algebraic equivalence in the quantum setting and compare them with the algebraic equivalence defined for our classical codes.

Topological stabilizer CSS codes can be represented as a length-2 dual exact sequence
\begin{equation}\label{eq:exact_sequence_quantum}
   R^{m_Z} \xrightarrow{H^{\dagger}_Z} R^{q} \xrightarrow{H_X} R^{m_X}, 
\end{equation}
where $H_Z$ and $H_X$ are the excitation maps for $Z$- and $X$-Pauli operators, 
respectively. Here, $R^q$ describes the qubits, $R^{m_Z}$ and $R^{m_X}$ are modules of $Z,X$ syndromes.  The requirement that the stabilizer code is topological is reflected in the fact that 
there are no logical operators with finite support. This is equivalent to 
$\ker H_X/\im H^{\dagger}_Z = 0$ and 
${\ker H_Z}/{\im H^{\dagger}_X} = 0$, 
or in other words, that the sequence is dual exact. Assuming that $H_X$ and $H_Z$ have full row rank, i.e., that there are no
trivial local degeneracies, dual exactness implies $m_X+m_Z=q$.

In the classical case, models without fractal 
generators can be represented as a dual exact sequence
\begin{equation}\label{eq:exact_sequence_classical}
    R^q \xrightarrow{H} R^{m} \xrightarrow{G^{\dagger}} R^{m-q},
\end{equation}
where \(R^{m-q}\) is the space of redundancies and \(G^\dagger\) is the map to redundancies. Since dual exactness is guaranteed by the absence of fractal generators in the classical model, a classical model without fractal generators corresponds, at the level of this dual sequence, to a topological quantum model. Under this correspondence, the excitation map $H$ is identified with the generator matrix $\sigma_Z = H_Z^\dagger$ of the $Z$-Pauli operators, while the redundancy generator $G^\dagger$ plays the role of the $X$-Pauli parity-check matrix $H_X$.

The idea of Haah \cite{Haah_2013} is to generalize the sequence in Eq.~\eqref{eq:exact_sequence_quantum} to another exact sequence 
that works in the more generic setting of all topological stabilizer codes (not just CSS codes):
\begin{equation}
\label{eq:quantum_haah_exact}
    R^{m_X+m_Z} \xrightarrow{\sigma} R^{2q} \xrightarrow{\epsilon} R^{m_X+m_Z},
\end{equation}
where, letting $\Lambda$ be the $2q \times 2q$ swap matrix, we define 
\[
\sigma = \begin{pmatrix} H^{\dagger}_X & 0 \\ 0 & H^{\dagger}_Z \end{pmatrix}, \qquad
\Lambda = \begin{pmatrix} 0 & I_q \\ I_q & 0 \end{pmatrix}, \qquad
\epsilon = \sigma^{\dagger} \Lambda .
\]
Here $\sigma$ is the stabilizer matrix written in polynomial ring formalism, $I_m$ is the 
$m \times m$ identity matrix, and $\epsilon$ is determined by $\Lambda$ and $\sigma$. We note that the sequence in Eq.~\eqref{eq:quantum_haah_exact} is exact if and only 
if the sequence in Eq.~\eqref{eq:exact_sequence_quantum} is dual exact.  In particular, Eq.~\eqref{eq:quantum_haah_exact} now represents \emph{any} topological 
stabilizer code defined by a stabilizer matrix $\sigma$ that satisfies 
$\ker  \sigma^{\dagger} \Lambda= \im \sigma$.

The equivalence of models in the quantum case is then achieved by applying symplectic operations which preserve the 
exactness of sequence in Eq.~\eqref{eq:quantum_haah_exact}. Operations are detailed in \cite{Haah_2013}; generically they 
consist of all column operations on $\sigma$, and a subset of row operations. Row operations 
have the interpretation of applying Clifford unitaries, while column operations correspond 
to redefining the stabilizers.

In the classical case we are allowed to work directly by applying all row and column 
operations on $H$, followed by certain row and column operations on $G$ that preserve 
the dual exactness in Eq.~\eqref{eq:exact_sequence_classical}, where the operations on 
$G$ are uniquely specified by those on $H$. This is equivalent to applying a subset of 
the operations presented in \cite{Haah_2013} to $\sigma$ that act within the $H^{\dagger}_Z$ and 
$H^{\dagger}_X$ blocks, without mixing them.

Finally, we note that there is no classical analogue of Eq.~\eqref{eq:quantum_haah_exact}. The reason is that whereas in quantum models mixing $Z$ and $X$ terms 
is physically meaningful as it produces valid Pauli operators, mixing local constraints 
with their redundancies has no physical meaning.

\section{Extension to Finite Positive Couplings}
\label{app:finite-couplings}
In the main text we set all coupling constants equal to one, $J_i=1$. Here we extend the discussion to arbitrary translation-invariant positive couplings, $0<J_i<\infty$. We first show that such systems admit the same algebraic description as in the main text, given by an excitation matrix $H$ over the Laurent polynomial ring $\Laurent$, now with a positive coupling $J_i$ associated to each row of $H$ and kept fixed throughout.
This description lets us extend the row operations, column operations, and coarse-graining transformations of the main text to act on $H$ as before, while keeping track of the coupling $J_i$ attached to each row. The precise transformation rules for the couplings are given below. With these rules, we can generalize the main results from the main text, in particular:
\begin{itemize}
    \item coarse graining describes $H$ with respect to a larger unit cell, without changing the local interactions or the coupling $J_i$ attached to each of them, so it leaves the system, and hence $g_m(\Phi_H)$, $|g_m(\Phi_H)|$, and $f(H,\beta)$, entirely unchanged;
    \item if $H'$ is obtained from $H$ by row operations only, the unfrustrated ground-state manifold itself is unchanged, $g_m(\Phi_H)=g_m(\Phi_{H'})$;
    \item if $H'$ is obtained from $H$ by column operations only, only its cardinality is unchanged, $|g_m(\Phi_H)|=|g_m(\Phi_{H'})|$, and additionally the infinite-system free-energy density is unchanged, $f(H,\beta)=f(H',\beta)$ for every $\beta$;
\end{itemize}
Combining all three moves, if $H'$ is obtained from $H$ by any finite sequence of coarse-graining, row, and column operations, with couplings transported accordingly, then $|g_m(\Phi_H)|=|g_m(\Phi_{H'})|$ in general; if this cardinality is nonzero and finite, Proposition~\ref{prop:g_m} gives that both $\Phi_H$ and $\Phi_{H'}$ satisfy Peierls' condition. As a consequence, the main structure theorem (Theorem~\ref{theorem:main_thm}) continues to hold for arbitrary couplings $J_i$.

We now set up the formalism for tracking couplings under an equivalence move. We attach a coupling $J_i$ to each row of $H$, i.e.\ to each local constraint, and write this schematically as
\begin{equation}
\left.
\begin{array}{c}
J_1\\
J_2\\
\vdots
\end{array}
\ \right|\
H.
\end{equation}
For example, the anisotropic Ising model
\begin{equation}
    \mathcal{H}
    =-J_1\sum_{x,y}\sigma_{x,y}\sigma_{x+1,y}-J_2\sum_{x,y}\sigma_{x,y}\sigma_{x,y+1}
\end{equation}
is represented by the weighted excitation map
\begin{equation}
\left.
H=\begin{array}{c}
J_1\\[2mm]
J_2
\end{array}
\ \right|\
\begin{pmatrix}
1+x\\
1+y
\end{pmatrix}.
\label{eq:weighted-ising-matrix}
\end{equation}
The algebraic data specifying the support of each interaction and the energetic data specifying its strength are thus kept separate.

The syndrome $e=Hx$ of a bit configuration $x$ inherits a coupling $J_i$ on each of its components, one per row of $H$. For instance, take $x=1$, i.e.\ a single bit flipped at the origin. Since $1$ is the multiplicative identity, $e=Hx=H$, so the syndrome is simply \eqref{eq:weighted-ising-matrix} itself: the first component, $1+x$, records violated checks at $(0,0)$ and $(1,0)$, each carrying energy $J_1$; the second component, $1+y$, records violated checks at $(0,0)$ and $(0,1)$, each carrying energy $J_2$.

Throughout, $e$ and $H$ remain polynomial vectors and matrices over $\mathbb F_2$, unchanged from the main text. We now turn to the equivalence operations: coarse-graining, row operations, and column operations.

\paragraph{Coarse-graining.} This causes no difficulty: it only changes the description of the translation structure (grouping several unit cells into one), without altering the local interaction represented by any given row or the coupling attached to it. The $J_i$ are simply carried through the coarse-graining unchanged, so it still just describes the same model.

\paragraph{Column operations.} These correspond to a relabelling, or change of basis, of the bit variables, $H'=HE$ with $E$ invertible. Since they act on columns, they never mix rows carrying different $J_i$; the coupling attached to each row is therefore untouched by a column operation. For example,
\begin{equation}
\left.
\begin{array}{c}
J_1\\
J_2
\end{array}
\ \right|\
\begin{pmatrix}
x+1 & x+y\\
x^2+1 & 1+y
\end{pmatrix}\to
\left.
\begin{array}{c}
J_1\\
J_2
\end{array}
\ \right|\
\begin{pmatrix}
y+1 & x+y\\
x^2+y & 1+y
\end{pmatrix},
\end{equation}
obtained by adding column 2 to column 1, leaves $J_1,J_2$ unchanged.

For a bit configuration $x$, let $x'=E^{-1}x$. Then $H'x'=Hx$, so column operations are a bijective relabelling of bit configurations that preserves the row index. This already shows that the cardinality of the unfrustrated ground-state manifold is unchanged, $|g_m(\Phi_H)|=|g_m(\Phi_{H'})|$; by Proposition~\ref{prop:g_m}, if this cardinality is nonzero and finite, both $\Phi_H$ and $\Phi_{H'}$ satisfy Peierls' condition.

The same bijection shows that column operations also preserve the infinite-system free energy density, by the argument of Proposition~\ref{prop:column_operations}, adapted to weighted energies. There, $H$ and $H'=HE$ are punctured to a finite box $\Lambda_\ell$ of size $\ell$, giving finite matrices $H_\ell,H'_\ell$ and an invertible restricted column operation $E_\ell$. The energy of a configuration $x$ is then $|H_\ell x|$, the Hamming weight of the syndrome, which with couplings present is replaced by the weighted energy $\|H_\ell x\|_J:=\sum_i J_i (H_\ell x)_i$. The first step of that proof, that $Z_{\Lambda_\ell}(H_\ell E_\ell,\beta)=Z_{\Lambda_\ell}(H_\ell,\beta)$ via the bijection $y=E_\ell x$, is unaffected, since it only relabels bit configurations without changing the rows of $H_\ell$ or the couplings attached to them. The remaining step bounds the difference between $H'_\ell$ and $H_\ell E_\ell$, which act identically except on at most $C\ell$ rows, for some constant $C$ independent of $\ell$. With couplings, this gives an energy discrepancy of at most $J_{\max}C\ell$, where $J_{\max}=\max_i J_i$, so still $\order{\ell}$. This contribution vanishes in the thermodynamic limit, and so
\[
f(H',\beta)=f(H,\beta)
\]
for every choice of couplings $0<J_i<\infty$.

\paragraph{Row operations.} These require more care, since they multiply local constraints and can therefore change the energetic representation of the Hamiltonian. When rows carry unequal couplings, a row operation should \emph{not} be read as multiplying the numerical values $J_i$; rather, the row operation multiplies the constraints while the coupling label attached to a row stays with that row. For example,
\begin{equation}
\left.
\begin{array}{c}
J_1\\
J_2
\end{array}
\ \right|\
\begin{pmatrix}
h_1\\
h_2
\end{pmatrix}\to \left.
\begin{array}{c}
J_1\\
J_2
\end{array}
\ \right|\
\begin{pmatrix}
h_1\\
h_1+h_2
\end{pmatrix},
\end{equation}
where the first row is added to the second: after the operation, $J_2$ is now the coupling of the transformed constraint $h_1+h_2$.

By definition, the unfrustrated ground-state manifold consists of
configurations minimizing every local potential term (Definition~\ref{def:definition_gm}). Since each $J_i>0$, minimizing $J_i\Phi_B$ selects exactly the same configurations as minimizing $\Phi_B$, so $g_m(\Phi_H)$ coincides with $g_m$ of the unweighted potential to which Proposition~\ref{prop:row_ops} applies, giving $g_m(\Phi_H)=g_m(\Phi_{H'})$. By Proposition~\ref{prop:g_m}, if $|g_m(\Phi_H)|$ is nonzero and finite, both $\Phi_H$ and $\Phi_{H'}$ satisfy Peierls' condition.

\medskip
Altogether, none of the three equivalence moves relies on the special choice $J_i=1$. The notion of a fractal generator (Section~\ref{sec:fractal_gen}) is defined purely from the algebraic structure of $H$, with no reference to couplings, and so likewise carries over unchanged to unequal couplings. Thus, using these equivalence relations, Theorem~\ref{theorem:main_thm} follows in the same manner, and the same holds for Theorem~\ref{thm:thermodynamics}.

\end{appendix}

\bibliography{bibliography_new}

\nolinenumbers

\end{document}